\documentclass[aps,prb,reprint,amsmath,amssymb,nofootinbib,floatfix]{revtex4-2}
\usepackage{graphicx,bm,hyperref,longtable}
\hypersetup{hidelinks}
\hypersetup{pdftitle={Atomic-to-collective evolution of subgap excitations in three-dimensional Coulomb-paired fermion condensates},pdfauthor={G. F. Mkrtchian}}
\newcommand{\ik}{\int\!\frac{d^3k}{(2\pi)^3}}
\newcommand{\C}{\mathcal C}
\begin{document}
\title{Atomic-to-collective evolution of subgap excitations in three-dimensional Coulomb-paired fermion condensates}
\author{G. F. Mkrtchian}
\email{mkrtchian@ysu.am}
\affiliation{Centre of Strong Fields Physics at Research Institute of Physics, Yerevan State University,
Yerevan 0025, Armenia}
\date{\today}
\begin{abstract}
As their density increases, charge-neutral two-component Coulomb systems (electron-hole matter, electron-positron matter) evolve from a dilute gas of hydrogenic pairs to a dense fluid of overlapping pairs. We study the collective excitations of this paired state at zero temperature in 3D using bare Coulomb Hartree-Fock-Bogoliubov theory and its conserving linearization. For equal masses the model is universal in the effective Bohr radius $a_X$ and binding energy $E_X$, so the results apply to excitonic systems with a static dielectric constant and for the spin-singlet paired branch to positronium. We follow three main subgap branches. In addition to the neutral Goldstone mode, the $1s\to2p$ transition develops into a charge-active branch whose spectral fractions approach the hydrogenic values at low density. The $2s$ transition develops into a Higgs-like amplitude mode which at $na_X^3=0.36$ is $0.38E_X$ below the pair-breaking threshold, carries most of the inverse moment amplitude spectral weight at zero momentum and modulates the gap at nearly constant shape. At zero momentum, the s-wave response reduces exactly to a radial problem that shows a Rydberg-like series of bound pair-breaking states at the threshold and no further resonance in the second-sheet region we searched. The dilute composite-boson description acquires substantial errors near $na_X^3\sim10^{-2}$, and within mean-field theory the uniform paired state is not self-bound.
\end{abstract}
\maketitle

\section{Introduction}
Excitons in bulk semiconductors are the solid state equivalent of hydrogen atoms and are expected to undergo condensation in a dense gas. Mean field theory \cite{Keldysh1968,Comte1982} provides an interpolation between the Bose-Einstein condensate of tightly bound excitons at low density and a BCS-like state of overlapping electron-hole pairs at high density (the electron-hole analog of the BCS-BEC crossover in attractive Fermi systems \cite{Eagles1969,Leggett1980,Nozieres1985}); the closely related excitonic insulator is the equilibrium version of this pairing \cite{Kozlov1965,Jerome1967,Littlewood2004}. Interest in the bulk problem has been rekindled by the sub-Kelvin studies of trapped paraexcitons \cite{Yoshioka2011} and by absorption imaging of an exciton condensate in Cu$_2$O \cite{Morita2022}. Positronium (Ps) is the cleanest realization of this physics: the masses are equal and there is no host band structure or background dielectric screening (screening by the electron-positron medium itself is a many-body effect which is neglected in the bare Coulomb approximation used here), and Bose condensation of Ps has long been the subject of study \cite{Platzman1994} (partly due to the proposal that a Ps condensate could be a source of coherent annihilation radiation \cite{Avetissian2014,Avetissian2015}). The dilute composite boson theory related to this has also predicted amplified photon-phonon pairs and coherent phonon radiation from condensed yellow series excitons in bulk Cu$_2$O \cite{Avetissian2017}. Whether such gain can be realized is a separate issue \cite{Lin2026}. Significant gain would require very high condensate densities at which the pairs begin to overlap and the BCS-BEC crossover can no longer be ignored; a description of the dense regime is therefore required.

We know a lot about the ground state across this crossover \cite{Comte1982,Kremp2008}, much less about its collective excitations. The two limits point to very different spectra. In the dilute limit the internal excitations are those of the isolated pair with the $1s\to2s$ and $1s\to2p$ transitions at $\tfrac34E_X$ (where $E_X$ is the exciton binding energy). In a dense paired fluid one would expect instead a Goldstone (Anderson--Bogoliubov) mode \cite{Goldstone1961,Anderson1958RPA}, an amplitude or Higgs-like mode near the pair breaking threshold \cite{Littlewood1982,PekkerVarma2015}, and for charged constituents a Coulomb restoring force in the charge channel. How the atomic transitions become many-body modes remains unsettled. Xue, Wu and MacDonald identified internal excited pair states in the amplitude response of dilute two-dimensional indirect-exciton condensates \cite{Xue2020}. Xuan, Song, and Sun used an ab initio Bethe--Salpeter approach to the collective excitations of excitonic insulators and identified phase and subgap Bardasis--Schrieffer modes in a semiconductor heterostructure \cite{Xuan2026}. Amplitude activity alone does not imply a distinct Higgs mode \cite{Littlewood1982}, and a feature near the threshold may be a spectral maximum rather than a pole \cite{Kurkjian2019,Phan2023}.

We follow the subgap excitations of the 3D equal-mass bare Coulomb-paired state from the atomic limit through the overlapping-pair regime. We employ Hartree--Fock--Bogoliubov (HFB) theory with full exchange (as in Ref.~\cite{Comte1982}) and calculate the excitations from its conserving linearization, the quasiparticle random phase approximation (QRPA) \cite{Anderson1958RPA,RingSchuck1980,BaymKadanoff1961}. For equal masses the only parameter is $na_X^3$ ($n$ being the density of either species and $a_X$ the effective Bohr radius), with momenta and energies in units of $a_X^{-1}$ and $E_X$ respectively; the results are thus applicable to the singlet paired branch of Ps and to any equal-mass electron--hole system with a static dielectric constant. Three things make the calculation quantitative. The hydrogenic limit fixes the energies, the $2s$--$2p$ degeneracy and the dipole normalization so the atomic origin of each branch can be tested rather than assumed. Since equilibrium and response come from the same energy functional, the number and the charge Ward identities are satisfied on the numerical grid. Finally, to distinguish between internal and collective deformations of the condensate, we introduce a condensate-weighted gap diagnostic, calibrated on the exact atomic $2s$ state, and test it against other bound states and against the change of the equilibrium gap with density.

The $2p$ state becomes a charge-active collective branch with low-density spectral weight approaching the hydrogenic values, and the $2s$ state evolves continuously into an amplitude mode that remains bound below the pair-breaking threshold, with its gap deformation being a nearly constant shape modulation of the gap magnitude. The atomic origin and collective amplitude character thus coexist in one mode. At zero momentum, where the s-wave response reduces exactly to a radial problem that we solve numerically and continue analytically, the threshold region contains a Rydberg-like series of bound pair-breaking states, infinite according to the asymptotic Coulomb analysis, and we find no further resonance in the second-sheet region we searched. The paired branch equation of state has positive pressure at all densities considered, and its sound velocity agrees with the Goldstone pole and with the static response wherever these have been calculated.

Several of the ingredients in this picture are known in the qualitative sense. The evolution of internal pair states into condensate modes has been demonstrated in the case of two-dimensional indirect excitons \cite{Xue2020}; subgap modes in the subdominant pairing channels (the Bardasis--Schrieffer modes) are generically present in excitonic insulators \cite{SunMillis2020,Xuan2026}; the equality of the Goldstone velocity and the equation of state sound velocity is guaranteed by the conserving approximation; and the isotropic equal mass electron-hole liquid is known to be unbound relative to the free exciton \cite{BrinkmanRice1973}. The new elements are the 3D bare Coulomb finite momentum QRPA with full exchange, the quantitative tracking of the hydrogenic spectral fractions into the dense regime, the exact zero momentum continuation with its Coulomb series and a tested characterization of how the $2s$ state acquires amplitude character.

The scope of these results should be stated clearly. We study the restricted singlet-paired HFB branch, which in the dilute limit connects to para-Ps and, for the spin-independent Hamiltonian, is degenerate with symmetry-related unpolarized triplet-paired branches; within HFB the fully spin-polarized case follows from it exactly by doubling the density, except in the charge-active sector (Sec.~\ref{sec:model}); correlated electron--positron theories show that it need not be the true ground state \cite{Boron1986,Lantto1987}, and it lies above the energy of Ps$_2$ molecules \cite{Bubin2006}. We include no spin-resolved dynamics, dynamical screening, finite temperature, or annihilation. Bare exchange without correlation becomes quantitatively unreliable at $na_X^3\gtrsim10^{-2}$, where the main changes occur; in the electron gas, correlation largely compensates the exchange contribution to the compressibility, so the dense-side equation of state and sound velocity are properties of the Hartree--Fock functional. For unequal masses only the ground state and the zero-momentum response carry over, under a condition stated in Sec.~\ref{sec:model}; a material-specific prediction would also require band anisotropy, degeneracies, and frequency-dependent screening \cite{Kremp2008}. The finite-momentum pair-breaking continuum is not grid-converged, and we make no claims about linewidths there.

The paper is organized as follows. Section~\ref{sec:model} introduces the Hamiltonian, the natural units, and the HFB equations, and Sec.~\ref{sec:tdhfb} the linearized time-dependent equations and their conservation laws. Sec.~\ref{sec:dilute} discusses the dilute limit, Sec.~\ref{sec:crossover} the evolution of the equilibrium from bound to overlapping pairs, and Sec.~\ref{sec:eos} the equation of state. Sections~\ref{sec:spectra} and \ref{sec:higgs} present the excitation spectra and the amplitude dynamics, including the zero-momentum continuum. Section~\ref{sec:concl} summarizes the conclusions.

\section{Microscopic Hamiltonian, units, and mean-field theory}\label{sec:model}
We consider two species, $a=e,h$, the negative and the positive one (for Ps, the positron), with charges $z_e=-1$, $z_h=+1$ and effective masses $m_a^*$. Each species has two spin states and density $n$ including both spins. With $\epsilon_{a,k}=\hbar^2k^2/(2m_a^*)$, chemical potentials $\mu_a$, and the Coulomb transform $v_q=4\pi C/q^2$, $C=e^2/(4\pi\epsilon_0\epsilon_r)$, the grand Hamiltonian $K=H-\sum_a\mu_aN_a$ reads
\begin{align}
K={}&\sum_{a\mathbf k\sigma}(\epsilon_{a,k}-\mu_a)c^\dagger_{a\mathbf k\sigma}c_{a\mathbf k\sigma}\nonumber\\
&+\frac1{2V}\sum_{\mathbf q\ne0}v_q\sum_{ab}z_az_b\nonumber\\
&\times\sum_{\mathbf k\sigma,\mathbf k'\sigma'}c^\dagger_{a,\mathbf k+\mathbf q,\sigma}c^\dagger_{b,\mathbf k'-\mathbf q,\sigma'}c_{b\mathbf k'\sigma'}c_{a\mathbf k\sigma}.\label{eq:ham}
\end{align}
Total momentum, every spin, and the numbers $N_e$ and $N_h$ are conserved. The interaction is the normal-ordered form of $(2V)^{-1}\sum_{\mathbf q\ne0}v_q\rho_Z(\mathbf q)\rho_Z(-\mathbf q)$ with the charge-number density $\rho_Z(\mathbf q)=\sum_{a\mathbf k\sigma}z_ac^\dagger_{a,\mathbf k+\mathbf q,\sigma}c_{a\mathbf k\sigma}$, i.e., $V(r)=z_az_bC/r$, attractive between unlike charges. We restrict the system to the globally neutral sector, $N_e=N_h$, and omit the uniform $\mathbf q=0$ Coulomb mode. This prescription does not screen the interaction at any nonzero momentum. The static constant $\epsilon_r$ is a model parameter; for positronium $\epsilon_r=1$ and $m_e^*=m_h^*=m_e$.

\textit{Units.} Let us introduce the reduced mass $m_r=m_e^*m_h^*/(m_e^*+m_h^*)$ and define
\begin{equation}
a_X=\frac{4\pi\epsilon_0\epsilon_r\hbar^2}{m_re^2},\qquad E_X=\frac{\hbar^2}{2m_ra_X^2},\label{eq:units}
\end{equation}
so that $C=2E_Xa_X$ and the isolated pair has the ground-state energy $-E_X$. We measure momenta by $\mathbf K=a_X\mathbf k$ and $\mathbf Q=a_X\mathbf q$, densities by $\tilde n=na_X^3$, and chemical potentials, gaps, and quasiparticle energies by $\tilde\mu=\mu/E_X$, $\tilde\Delta=\Delta/E_X$, $\tilde E=E/E_X$. The natural units of pressure and sound velocity are $E_X/a_X^3$ and $E_Xa_X/\hbar$. For Ps we have $m_r=m_e/2$, $a_X=a_{\rm Ps}=2a_0=0.1058354$ nm, $E_X=E_h/4=6.8028466$ eV, $na_X^3=1.18548\times10^{-3}$ at $n=10^{21}\,\mathrm{cm}^{-3}$, $E_X/a_X^3=9.194\times10^{11}$ Pa, and $E_Xa_X/\hbar=\alpha c/2=1.09385\times10^6$ m/s (Supplemental Table~\ref{sm:tab:units}). Principal energies are quoted in eV for Ps together with $E/E_X$, and pressures and velocities in Pa and m/s together with the natural units.

\textit{Scaling.} For equal masses, $m_e^*=m_h^*=m=2m_r$, we have $\epsilon_k=E_XK^2/2$ and $v_q=8\pi E_Xa_X^3/Q^2$. Hence the Hamiltonian is $E_X$ times a parameter-free operator in the coordinates $\mathbf K$, and every dimensionless observable is a function of $na_X^3$ alone (and of $qa_X$ for the response). All calculations reported here are performed for this equal-mass case; within the present HFB/QRPA approximation they apply directly to the singlet-paired branch of Ps and, within the static-$\epsilon_r$ model, to any equal-mass electron--hole system at the same $na_X^3$. Grid cutoffs are quoted as $Ka_X$.

\textit{Trial state and energy functional.} We write $e_{\mathbf k\sigma}=c_{e\mathbf k\sigma}$ and $h_{\mathbf k\sigma}=c_{h\mathbf k\sigma}$ and take the BCS--Leggett state \cite{Leggett1980,Comte1982}
\begin{equation}
|\Phi\rangle=\prod_{\mathbf k}\bigl(u_k+v_k\,e^\dagger_{\mathbf k\uparrow}h^\dagger_{-\mathbf k\downarrow}\bigr)\bigl(u_k-v_k\,e^\dagger_{\mathbf k\downarrow}h^\dagger_{-\mathbf k\uparrow}\bigr)|0\rangle,\label{eq:bcs}
\end{equation}
with $|u_k|^2+|v_k|^2=1$. For $|v_k|\ll1$ it reduces to $|0\rangle+\sum_{\mathbf k}v_k(e^\dagger_{\mathbf k\uparrow}h^\dagger_{-\mathbf k\downarrow}-e^\dagger_{\mathbf k\downarrow}h^\dagger_{-\mathbf k\uparrow})|0\rangle+\dots$, a spin-singlet pair with relative wave function $v_k$; for overlapping pairs the same state is a BCS state. Charge conservation excludes normal interspecies coherence and same-species pairing, and the only nonzero one-body averages are
\begin{align}
\langle c^\dagger_{a\mathbf k\sigma}c_{a\mathbf k'\sigma'}\rangle&=\delta_{\mathbf k\mathbf k'}\delta_{\sigma\sigma'}\nu_{a,k},\nonumber\\
\langle h_{-\mathbf k\downarrow}e_{\mathbf k\uparrow}\rangle&=-\langle h_{-\mathbf k\uparrow}e_{\mathbf k\downarrow}\rangle=F_k.\label{eq:contractions}
\end{align}
For the state (\ref{eq:bcs}), $\nu_{e,k}=\nu_{h,k}=|v_k|^2$ and $F_k=u_k^*v_k$; HFB theory allows all quasi-free states with these symmetries, for which $\nu_{e}$ and $\nu_h$ may differ. The anomalous spin matrix is the singlet $F_k(i\sigma_y)_{\sigma\sigma'}$; its two paired blocks, $(e\!\uparrow,h\!\downarrow)$ and $(e\!\downarrow,h\!\uparrow)$, are related by the gauge change $h_{-\mathbf k\uparrow}\to-h_{-\mathbf k\uparrow}$.

Because the state is quasi-free, the average of the interaction in Eq.~(\ref{eq:ham}) follows from Wick's theorem,
\begin{align}
\langle c^\dagger_1c^\dagger_3c_4c_2\rangle={}&\langle c^\dagger_1c_2\rangle\langle c^\dagger_3c_4\rangle-\langle c^\dagger_1c_4\rangle\langle c^\dagger_3c_2\rangle\nonumber\\
&+\langle c^\dagger_1c^\dagger_3\rangle\langle c_4c_2\rangle,\label{eq:wick}
\end{align}
with $1=(a,\mathbf k+\mathbf q,\sigma)$, $2=(a,\mathbf k,\sigma)$, $3=(b,\mathbf k'-\mathbf q,\sigma')$, and $4=(b,\mathbf k',\sigma')$. The direct term requires $\mathbf q=0$ and vanishes in the uniform neutral state; for a nonuniform state it gives the charge energy $\mathcal E_{\rm dir}=(2V^2)^{-1}\sum_{\mathbf q\ne0}v_q|\langle\rho_Z(\mathbf q)\rangle|^2$. The exchange term requires $a=b$, $\sigma=\sigma'$, and $\mathbf k'=\mathbf k+\mathbf q$, and gives $-\nu_{a,|\mathbf k+\mathbf q|}\nu_{a,k}$; the spin sum cancels the factor $1/2$. The anomalous term requires $a\ne b$, opposite spins, and $\mathbf k'=-\mathbf k$, and gives $z_ez_hF^*_{|\mathbf k+\mathbf q|}F_k$ for each of the two paired blocks and each of the two orderings $(a,b)=(e,h),(h,e)$. With $V^{-1}\sum_{\mathbf k}\to\int_k\equiv\ik$ and $(\C f)_k=\int_{k'}v_{|\mathbf k-\mathbf k'|}f_{k'}$, the energy density $\mathcal E=\langle K\rangle/V+\sum_a\mu_an_a$ is
\begin{align}
\mathcal E={}&2\ik(\epsilon_{e,k}\nu_e+\epsilon_{h,k}\nu_h)-\sum_a\ik\nu_a\C\nu_a\nonumber\\
&-2\ik F^*\C F+\mathcal E_{\rm dir},\label{eq:energy}
\end{align}
with $n_a=2\int_k\nu_{a,k}$. The three factors of 2 count spins, the absent factor in the exchange terms reflects the cancelled $1/2$, and the factor 2 of the anomalous term counts the paired blocks. The term $\mathcal E_{\rm dir}$ vanishes in the uniform balanced state, while both exchange terms remain essential and the anomalous term is negative because of the electron--hole attraction. Minimizing $\langle K\rangle$ over quasi-free states, for the state (\ref{eq:bcs}) over $u_k$ and $v_k$, gives the self-consistent fields $\Sigma_a=-\C\nu_a$ and $\Delta=\C F$. For equal masses and $\nu_e=\nu_h=\nu$ we have
\begin{align}
\xi_k&=\epsilon_k-\mu+\Sigma_F(k),&E_k&=\sqrt{\xi_k^2+\Delta_k^2},\\
\nu_k&=\tfrac12(1-\xi_k/E_k),&F_k&=\Delta_k/(2E_k),
\end{align}
with the number equation $n=2\int_k\nu_k$. Unlike the three-dimensional contact-interaction BCS model, whose bare gap equation is ultraviolet divergent and whose coupling must be renormalized through the scattering length \cite{Leggett1980,Nozieres1985}, the bare-Coulomb HFB equations require no ultraviolet renormalization. For $k$ much larger than the characteristic momenta of the pair amplitude, the leading contribution to the Coulomb convolution gives $\Delta_k\sim\Gamma/k^2$, where $\Gamma=4\pi C\int_kF_k$. Since $E_k\sim\epsilon_k\propto k^2$, it follows that $F_k\sim k^{-4}$ and $\nu_k\sim k^{-8}$, ensuring ultraviolet convergence of the gap, number, and energy integrals. Nevertheless, the omitted contribution to the squared gap norm, $\|\Delta\|^2=a_X^3\int_k|\Delta_k|^2$, decreases only as $1/K$ with the momentum cutoff $K$. This slow convergence explains the cutoff sensitivity of the normalized amplitude residues discussed in Sec.~\ref{sec:precision} and quantified in Supplemental Secs.~\ref{sm:sec:algorithms} and \ref{sm:sec:cutoff}. This ultraviolet behavior differs from that of spatially indirect two-dimensional exciton condensates, where finite layer separation exponentially suppresses the interlayer pairing interaction at large momentum \cite{Xue2020}. For coplanar two-dimensional particles with unscreened $1/r$ attraction, by contrast, $\Delta_k\sim k^{-1}$, and the unweighted gap norm diverges logarithmically. In the units of Eq.~(\ref{eq:units}) these equations take the form $\tilde\xi_K=K^2/2-\tilde\mu+\tilde\Sigma_F(K)$, $(\tilde\C f)_K=8\pi\int\!d^3K'/(2\pi)^3\,f_{K'}/|\mathbf K-\mathbf K'|^2$, and $na_X^3=2\int\!d^3K/(2\pi)^3\,\nu_K$. The gap is real and positive in the equilibrium gauge. The energy per pair is $e=\mathcal E/n$.

\textit{Unequal masses.} Let us introduce $\xi^\pm=(\xi_e\pm\xi_h)/2$. Then the quasiparticle energies of a paired block are $E_k\pm\xi_k^-$ with $E_k=[(\xi_k^+)^2+\Delta_k^2]^{1/2}$, and $\epsilon_{e,k}+\epsilon_{h,k}=E_XK^2$ for any mass ratio. If $E_k>|\xi^-_k|$ at every $k$ for some $\mu_e-\mu_h$, the balanced ground state has $\nu_e=\nu_h$, and the equations above hold with $\mu\to(\mu_e+\mu_h)/2$. Hence, in units of $a_X$ and $E_X$, the equilibrium, the energy per pair, the pressure, and the zero-momentum response of Sec.~\ref{sec:qzero} are independent of $m_e^*/m_h^*$, while Eq.~(\ref{eq:eos}) with $M=m_e^*+m_h^*$ multiplies the sound velocity by $2\sqrt{m_e^*m_h^*}/(m_e^*+m_h^*)$ (Supplemental Sec.~\ref{sm:sec:unequal}). We have not evaluated this condition for any mass ratio, and the finite-$q$ results depend on the mass ratio; thus we make no unequal-mass claims beyond these exact statements.

\textit{Spin sectors.} The pair operator in Eq.~(\ref{eq:bcs}) is a spin singlet, so the BCS--Leggett state has total spin zero. In the dilute positronium limit it connects to para-Ps, whose isolated vacuum lifetime is about $125$ ps; annihilation is not included in the present Hamiltonian. Because Eq.~(\ref{eq:ham}) is spin independent, it is invariant under separate electron and positron spin rotations, $SU(2)_e\times SU(2)_h$, under which the anomalous spin matrix transforms as $F_k\,i\sigma_y\to U_eF_k\,i\sigma_yU_h^T$. The singlet is invariant only under the diagonal subgroup $U_e=U_h$, which classifies para- and ortho-Ps. An independent positron-spin rotation, equivalent up to an overall species phase to the block gauge transformation introduced above, maps the singlet-paired state onto degenerate triplet-paired states, including the unpolarized $M_S=0$ ortho-Ps configuration. These states have identical HFB energies and scalar number and charge responses; their pairing responses are equivalent under the corresponding rotation of the probe. Hyperfine interactions and annihilation, which distinguish physical para- and ortho-Ps, are absent from the model. For excitons, whether a pair is optically bright or dark depends on the band spin conventions and selection rules and does not follow from the spin labels in Eq.~(\ref{eq:bcs}).

The fully spin-polarized ortho-Ps gas considered in condensation proposals \cite{Platzman1994} is a different state, not connected to the singlet by a spin rotation. For the fully polarized state with the single paired block $(e\!\uparrow,h\!\uparrow)$, the functional (\ref{eq:energy}) loses its spin factors 2 and the number equation becomes $n=\int_k\nu_k$. With the same $\nu_k$ and $F_k$, the polarized system at density $n$ therefore satisfies the HFB equations of the singlet-paired system at $2n$, with the same $\mu$, energy per pair, quasiparticle spectrum, and sound velocity, and half its pressure; the dilute pair coupling doubles. The mapping extends to the fluctuations that do not couple to the charge density, which include the Goldstone and $2s$-derived branches, and to the zero-momentum response of Sec.~\ref{sec:qzero}. In the charge-active sector the direct term, which carries the spin factor 2 in Eq.~(\ref{eq:AB}), is halved. Correlation effects that distinguish the two cases, such as Ps$_2$ formation, which requires opposite spins, lie outside the theory.

We characterize the pairs by their rms radius and the condensed-pair density,
\begin{equation}
r_{\rm pair}^2=\frac{\int_k|\nabla_k F_k|^2}{\int_k|F_k|^2},\qquad n_0=2\ik|F_k|^2,
\end{equation}
and report the pair fraction $n_0/n$, $k_F=(3\pi^2n)^{1/3}$, $E_F=\hbar^2k_F^2/(2m)=E_X(k_Fa_X)^2/2$, $na_X^3$, and the overlap $r_{\rm pair}n^{1/3}$. A large overlap, however, does not by itself imply a controlled weak-coupling BCS regime.

\section{Collective modes from linearized time-dependent HFB}\label{sec:tdhfb}
We calculate collective excitations by linearizing the time-dependent Hartree--Fock--Bogoliubov (TDHFB) equations about the self-consistent paired state of Sec.~\ref{sec:model}. This is the quasiparticle random-phase approximation (QRPA), known in the theory of superconductivity as the generalized RPA: the normal densities and the electron--hole pairing amplitude fluctuate simultaneously, and their induced mean fields are recalculated from the same Coulomb interaction as in equilibrium \cite{Anderson1958RPA,Nambu1960,RingSchuck1980,BlaizotRipka1986}. Deriving the equilibrium and the fluctuating fields from one energy functional, Eq.~(\ref{eq:energy}), makes the response conserving \cite{BaymKadanoff1961,Baym1962}; we substitute neither an independent screened kernel nor an exchange-free response. Below we give the equations that define our numerical modes; the discretization, detailed derivations, and numerical checks are described in the Supplemental Material~\cite{SupplementalMaterial}. Here and in the following sections we consider equal masses.

\textit{Dynamical variables.} In one of the two equivalent singlet spin blocks we introduce the Nambu spinor $\Psi_{\mathbf p}=(e_{\mathbf p},h_{-\mathbf p}^{\dagger})^T$, with $e_{\mathbf p}=c_{e,\mathbf p,\uparrow}$ and $h_{-\mathbf p}=c_{h,-\mathbf p,\downarrow}$. In a homogeneous state the generalized density matrix \cite{RingSchuck1980,BlaizotRipka1986} collects the normal occupations and the anomalous electron--hole correlation,
\begin{equation}
 R_{\mathbf p}=
 \begin{pmatrix}
  \langle e_{\mathbf p}^{\dagger}e_{\mathbf p}\rangle & \langle h_{-\mathbf p}e_{\mathbf p}\rangle\\
  \langle e_{\mathbf p}^{\dagger}h_{-\mathbf p}^{\dagger}\rangle & 1-\langle h_{-\mathbf p}^{\dagger}h_{-\mathbf p}\rangle
 \end{pmatrix},\label{eq:tdhfb_R}
\end{equation}
where the lower-right entry follows from fermionic anticommutation. In equilibrium $h_{\mathbf p}=\xi_{\mathbf p}\tau_z-\Delta_{\mathbf p}\tau_x$, $E_{\mathbf p}=(\xi_{\mathbf p}^2+\Delta_{\mathbf p}^2)^{1/2}$, and $R^{(0)}_{\mathbf p}=(I-h_{\mathbf p}/E_{\mathbf p})/2$, which reproduces $\nu_{\mathbf p}$ and $F_{\mathbf p}$ of Sec.~\ref{sec:model}. Within TDHFB the density matrix evolves as
\begin{equation}
 i\hbar\,\partial_tR=[h[R]+U^{\rm ext}(t),R],\label{eq:tdhfb_evolution}
\end{equation}
where $h[R]$ contains the instantaneous Coulomb exchange, pairing, and direct charge fields obtained by varying Eq.~(\ref{eq:energy}), and $U^{\rm ext}$ is a weak probe.

\textit{Linearized equations at finite momentum.} Let $\mathbf p_\pm=\mathbf k\pm\mathbf q/2$ and write a fluctuation of momentum $\mathbf q$ and energy $\Omega=\hbar\omega$ as $D_{\mathbf q}(\mathbf k)e^{-i\Omega t/\hbar}$, with $D_{ij}=\delta\langle\Psi_j^\dagger(\mathbf p_-)\Psi_i(\mathbf p_+)\rangle$, i.e.,
\begin{equation}
 D_{\mathbf q}(\mathbf k)=
 \begin{pmatrix}
  \delta\langle e^\dagger_{\mathbf p_-}e_{\mathbf p_+}\rangle & \delta\langle h_{-\mathbf p_-}e_{\mathbf p_+}\rangle\\
  \delta\langle e^\dagger_{\mathbf p_-}h^\dagger_{-\mathbf p_+}\rangle & -\delta\langle h^\dagger_{-\mathbf p_+}h_{-\mathbf p_-}\rangle
 \end{pmatrix}.\label{eq:tdhfb_D}
\end{equation}
The diagonal entries are the electron and hole density fluctuations (the latter with the hole sign). The two anomalous entries involve electron--hole pairs of total momentum $+\mathbf q$ and $-\mathbf q$, respectively; at fixed $(\mathbf q,\Omega)$ they are independent amplitudes, not complex conjugates of each other. Hermiticity relates Fourier components at opposite momenta and frequencies, $D_{-\mathbf q}(\mathbf k)=D_{\mathbf q}(\mathbf k)^\dagger$ with the frequency reversed. With $\rho(\mathbf q)=\sum_{\mathbf k}c^\dagger_{\mathbf k+\mathbf q}c_{\mathbf k}$, $D_{\mathbf q}$ describes the response at $-\mathbf q$ to a source at $\mathbf q$. Linearizing Eq.~(\ref{eq:tdhfb_evolution}) gives
\begin{align}
 \Omega D_{\mathbf q}={}&h_+D_{\mathbf q}-D_{\mathbf q}h_-\nonumber\\
 &+(\delta h_{\mathbf q}+U_{\mathbf q})R_--R_+(\delta h_{\mathbf q}+U_{\mathbf q}),\label{eq:tdhfb_linear}\\
 \delta h_{\mathbf q}={}&-\C D_{\mathbf q}-v_q\,\delta n_Z(\mathbf q)\,I,\label{eq:induced}\\
 \delta n_N={}&2\ik\operatorname{tr}(\tau_zD_{\mathbf q}),\nonumber\\
 \delta n_Z={}&-2\ik\operatorname{tr}D_{\mathbf q},\label{eq:tdhfb_densities}
\end{align}
with $h_\pm=h_{\mathbf p_\pm}$ and $R_\pm=R^{(0)}_{\mathbf p_\pm}$. The convolution $\C$ acts on each of the four entries of $D$; it contains both exchange fields and both pairing quadratures. The direct term $v_q\,\delta n_Z$ acts only for $q\ne0$, the uniform charge component being excluded by neutrality; multiplying $n_Z$ by $e$ gives the electric charge density. Equation~(\ref{eq:tdhfb_linear}) is therefore a coupled integral equation for all four entries of $D$, not four independent single-particle equations.

\textit{Equations solved for the modes.} For each $\mathbf p_\pm$ let $|o_\pm\rangle$ and $|u_\pm\rangle$ be the real eigenvectors of $h_\pm$ with eigenvalues $-E_\pm$ and $+E_\pm$, so that $R_\pm=|o_\pm\rangle\langle o_\pm|$. Linearizing the idempotency $(R^{(0)})^2=R^{(0)}$ of the zero-temperature HFB state restricts the fluctuation to
\begin{equation}
 D_{\mathbf q}(\mathbf k)=x_{\mathbf k}\,|u_+\rangle\langle o_-|+y_{\mathbf k}\,|o_+\rangle\langle u_-|,\label{eq:tdhfb_xy}
\end{equation}
which removes rotations within the occupied or unoccupied subspaces but no physical fluctuation of the HFB state. Projecting Eq.~(\ref{eq:tdhfb_linear}) onto the two components gives
\begin{align}
 (\Omega-E_+-E_-)\,x_{\mathbf k}&=\langle u_+|\delta h_{\mathbf q}+U_{\mathbf q}|o_-\rangle,\label{eq:tdhfb_x}\\
 (\Omega+E_++E_-)\,y_{\mathbf k}&=-\langle o_+|\delta h_{\mathbf q}+U_{\mathbf q}|u_-\rangle,\label{eq:tdhfb_y}
\end{align}
where $\delta h_{\mathbf q}$ is obtained by inserting Eq.~(\ref{eq:tdhfb_xy}) into Eq.~(\ref{eq:induced}). Without the induced field the only solutions would be the two-quasiparticle continuum $\Omega=E_++E_-$. The induced exchange and pairing fields produce the bound internal pair excitations (the $2s$- and $2p$-derived states of Sec.~\ref{sec:dilute}) and the Goldstone mode, and the direct term adds the Coulomb restoring force in the charge channel.

On the momentum grid with quadrature weights $w_{\mathbf k}$ we set $X_{\mathbf k}=\sqrt{w_{\mathbf k}}\,x_{\mathbf k}$ and $Y_{\mathbf k}=\sqrt{w_{\mathbf k}}\,y_{\mathbf k}$. Since the equilibrium spinors are real, Eqs.~(\ref{eq:tdhfb_x}) and (\ref{eq:tdhfb_y}) with $U_{\mathbf q}=0$ take the standard QRPA form \cite{RingSchuck1980,BlaizotRipka1986}
\begin{equation}
 \begin{pmatrix}\mathsf A&\mathsf B\\-\mathsf B&-\mathsf A\end{pmatrix}\begin{pmatrix}X\\Y\end{pmatrix}=\Omega\begin{pmatrix}X\\Y\end{pmatrix},\label{eq:qrpa}
\end{equation}
with the real symmetric matrices
\begin{align}
 \mathsf A_{\mathbf k\mathbf k'}={}&(E_++E_-)\delta_{\mathbf k\mathbf k'}-\sqrt{w_{\mathbf k}w_{\mathbf k'}}\nonumber\\
 &\times\Bigl[v_{|\mathbf k-\mathbf k'|}\langle u_+|u_+'\rangle\langle o_-'|o_-\rangle-2v_q\,\zeta_{\mathbf k}\zeta_{\mathbf k'}\Bigr],\nonumber\\
 \mathsf B_{\mathbf k\mathbf k'}={}&-\sqrt{w_{\mathbf k}w_{\mathbf k'}}\nonumber\\
 &\times\Bigl[v_{|\mathbf k-\mathbf k'|}\langle u_+|o_+'\rangle\langle u_-'|o_-\rangle+2v_q\,\zeta_{\mathbf k}\zeta_{\mathbf k'}\Bigr].\label{eq:AB}
\end{align}
Primed spinors are evaluated at $\mathbf k'$, and $\zeta_{\mathbf k}=\langle u_+|o_-\rangle$. The first term in each bracket contains exchange and pairing; the second is the direct charge term. Positive-frequency modes are normalized by $X^\dagger X-Y^\dagger Y=1$. The matrix $S=\bigl(\begin{smallmatrix}\mathsf A&\mathsf B\\\mathsf B&\mathsf A\end{smallmatrix}\bigr)$ is the second variation of the HFB energy (the stability matrix). If $S$ is positive definite, the HFB state is a local minimum and all $\Omega_j$ are real \cite{thouless1960,thouless1961}. The reflection $k_z\to-k_z$ along $\mathbf q$ (equivalent to inversion within the axisymmetric, $m=0$, sector computed here) interchanges $\mathbf p_+$ and $-\mathbf p_-$ and maps the $X$ component at $\mathbf k$ onto the $Y$ component at the reflected momentum. In the symmetric and antisymmetric combinations $a_e$ and $a_o$ of these two components, Eq.~(\ref{eq:qrpa}) reduces to $\Omega a_e=H_Oa_o$ and $\Omega a_o=H_Ea_e$, where $H_E$ and $H_O$ are the real symmetric restrictions of $S$ to the two parity sectors; hence $\Omega_j^2\in\operatorname{spec}(H_OH_E)$, and $S>0$ makes both blocks positive. In practice the action of the QRPA matrix on a vector is evaluated with Coulomb convolutions, without storing the matrix, whose dimension reaches about $3\times10^6$ on grid G and $6\times10^6$ on grid U. Selected eigenmodes are obtained iteratively from the even- and odd-sector matrices, and response functions from preconditioned GMRES solutions of Eqs.~(\ref{eq:tdhfb_x}) and (\ref{eq:tdhfb_y}). Each isolated mode is then checked by the residual of the full linearized equation~(\ref{eq:tdhfb_linear}), not only by the residual of a reduced eigenproblem.

\textit{Probes and response functions.} The external vertices are $U_N=\tau_z$ (total number), $U_Z=-I$ (charge difference), $U_A=f_\Delta\tau_x$ (pairing amplitude), and $U_P=f_\Delta\tau_y$ (pairing phase), where $f_\Delta$ is the normalized equilibrium gap profile (Sec.~\ref{sec:higgs}). For a probe $U_B$ we solve Eqs.~(\ref{eq:tdhfb_x}) and (\ref{eq:tdhfb_y}) at $z=\hbar\omega+i\eta$ and contract the resulting $D_B$ with $U_A$,
\begin{align}
 \chi_{AB}(\mathbf q,z)=2\sum_{\mathbf k}\sqrt{w_{\mathbf k}}\bigl[&\langle o_-|U_A|u_+\rangle X_{B,\mathbf k}\nonumber\\
 &+\langle u_-|U_A|o_+\rangle Y_{B,\mathbf k}\bigr],\label{eq:chi}
\end{align}
where the factor 2 counts the two paired spin blocks. All probes are spin symmetric, so both blocks respond identically; spin-antisymmetric (triplet-channel) fluctuations are not computed. Each mode $\Omega_j$ contributes a pole whose residue is fixed by the normalized $(X_j,Y_j)$ (Supplemental Sec.~\ref{sm:sec:residues}). The spectral matrix is $-(\chi-\chi^\dagger)/(2\pi i)$; a cross response is not in general the imaginary part of a scalar susceptibility.

\textit{Conservation laws.} Let $T_N=\tau_z$ and $T_Z=-I$ be the number and charge generators, $\delta n_T=2\int_k\operatorname{tr}(TD)$, and $U_{j_T}=(\epsilon_{\mathbf p_+}-\epsilon_{\mathbf p_-})\tau_zT/q$ the longitudinal current vertex in energy units ($\hbar$ times the particle-number or charge-number current vertex). Multiplying Eq.~(\ref{eq:tdhfb_linear}) by $T$ and integrating, the interaction contributions cancel identically, because exchange, pairing, and direct fields derive from one functional, and we obtain the continuity equation
\begin{equation}
 \Omega\,\delta n_T-q\,\delta j_T=2\ik\operatorname{tr}\bigl[T(U_{\mathbf q}R_--R_+U_{\mathbf q})\bigr],\label{eq:continuity}
\end{equation}
with $\delta j_T=2\int_k\operatorname{tr}(U_{j_T}D_{\mathbf q})$.
Vertex corrections thus enter through the induced fields, not through a separately defined current. The right-hand side vanishes for density probes but not for pair probes; omitting this contact term would produce a spurious conservation defect. At $q=0$ the uniform phase rotation $D_G=i[\tau_z/2,R^{(0)}]$ solves Eq.~(\ref{eq:tdhfb_linear}) with $\Omega=0$; this is the neutral Goldstone mode. We verify the discrete versions of Eq.~(\ref{eq:continuity}), the Goldstone solution, and the energy-weighted sum rule numerically (Supplemental Secs.~\ref{sm:sec:ward} and \ref{sm:sec:sumrules}).

\section{Dilute limit}\label{sec:dilute}
We first show that the general equations reduce to the problem of a single pair as $n\to0$.

\textit{Equilibrium.} At low density the pair amplitude is small, $F_k=O(n^{1/2})$, and $\nu_k\simeq|F_k|^2=O(n)$. The exchange self-energy $\Sigma_F=-\C\nu$ is then $O(n)$ and drops out, and $E_k\simeq\xi_k\simeq\epsilon_k-\mu>0$ because $\mu<0$. With $F_k=\Delta_k/(2E_k)$ and $2\epsilon_k=\epsilon_{e,k}+\epsilon_{h,k}=\hbar^2k^2/(2m_r)$, the gap equation $\Delta=\C F$ becomes
\begin{equation}
\Bigl[\frac{\hbar^2k^2}{2m_r}-2\mu\Bigr]F_k=(\C F)_k,\label{eq:dilute_gap}
\end{equation}
which in real space is the Schr\"odinger equation $[-\hbar^2\nabla^2/(2m_r)-C/r]F(\mathbf r)=2\mu F(\mathbf r)$ of the relative motion of one pair. Its lowest solution gives $2\mu\to-E_X$ and
\begin{equation}
F_k=\sqrt{n/2}\,\phi_{1s}(k),\qquad \phi_{1s}(k)=\frac{8\sqrt\pi\,a_X^{3/2}}{(1+k^2a_X^2)^2},\label{eq:dilute_F}
\end{equation}
where the normalization $\int_k\phi_{1s}^2=1$ follows from the number equation $n=2\int_k\nu_k\simeq2\int_kF_k^2$. The gap is $\Delta_k=2(\epsilon_k-\mu)F_k\simeq E_X(1+k^2a_X^2)F_k$. Under the gapped condition of Sec.~\ref{sec:model} the same holds for unequal masses with $\mu\to(\mu_e+\mu_h)/2$. The corrections of order $n$ give the pair--pair coupling of Sec.~\ref{sec:eos} and the dilute expansions of Ref.~\cite{Comte1982}.

\textit{Excitations.} In the same limit $u_k\to1$ and $v_k\to0$, so that $|o_\pm\rangle\to(0,1)^T$ and $|u_\pm\rangle\to(1,0)^T$. Then $\zeta_{\mathbf k}\to0$, the matrix $\mathsf B$ of Eq.~(\ref{eq:AB}) vanishes, and the $x$ and $y$ amplitudes decouple. The overlaps in $\mathsf A$ tend to unity, and with $E_++E_-\simeq\hbar^2k^2/(2m_r)+\hbar^2q^2/(2M)-2\mu$, where $M=m_e^*+m_h^*$ is the pair mass, Eq.~(\ref{eq:tdhfb_x}) becomes
\begin{equation}
\Bigl[\frac{\hbar^2k^2}{2m_r}x_{\mathbf k}-(\C x)_{\mathbf k}\Bigr]=\Bigl[\Omega+2\mu-\frac{\hbar^2q^2}{2M}\Bigr]x_{\mathbf k},\label{eq:dilute_qrpa}
\end{equation}
the same pair Schr\"odinger equation for the pair-amplitude fluctuation $x_{\mathbf k}$. The QRPA energies are therefore
\begin{equation}
\Omega_{\mathfrak n}(q)=E_X\Bigl(1-\frac1{\mathfrak n^2}\Bigr)+\frac{\hbar^2q^2}{2M}:\label{eq:dilute_levels}
\end{equation}
transitions of a condensed pair to its excited internal states with principal quantum number $\mathfrak n$, with center-of-mass recoil. The $\mathfrak n=1$ level is the free-pair dispersion, the dilute limit of the Goldstone mode (Sec.~\ref{sec:goldstone}). This quadratic dispersion follows from taking $n\to0$ at fixed nonzero $q$; at finite condensate density the $q\to0$ Goldstone dispersion is linear, so these limits do not commute, as in the Bogoliubov form $[\epsilon_q(\epsilon_q+2gn)]^{1/2}$ with $\epsilon_q=\hbar^2q^2/(2M)$ and the pair coupling $g$ of Sec.~\ref{sec:eos}. The level $\mathfrak n=2$ gives the degenerate $2s$ and $2p$ levels at $\tfrac34E_X$; and the pair-breaking threshold tends to $E_X$. For Ps, $E_X=6.8028466$ eV and $\tfrac34E_X=5.1021349$ eV. These internal-state energies do not depend on the mass ratio.

The weights of these transitions are fixed by the hydrogenic wave functions. For $z$ polarization only the $m=0$ member of the $2p$ multiplet couples, and its exact oscillator-strength fraction is $8192/19683=0.41619672$; no additional factor of three applies. In units of $4\pi\epsilon_0\epsilon_ra_X^3$ the total static polarizability is $9/2$ and the $2p$ contribution is $524288/177147$, i.e., a fraction $1048576/1594323=0.65769358$. For equal masses the number and charge vertices act on the relative coordinate as $2\cos(\mathbf q\cdot\mathbf r/2)$ and $2\sin(\mathbf q\cdot\mathbf r/2)$, which gives leading residues $\propto q^4$ for $2s$ and $\propto q^2$ for $2p$. Section~\ref{sec:atomic} follows these levels to finite density.

\section{From bound to overlapping pairs}\label{sec:crossover}
\begin{figure*}[!t]\includegraphics[width=.86\textwidth]{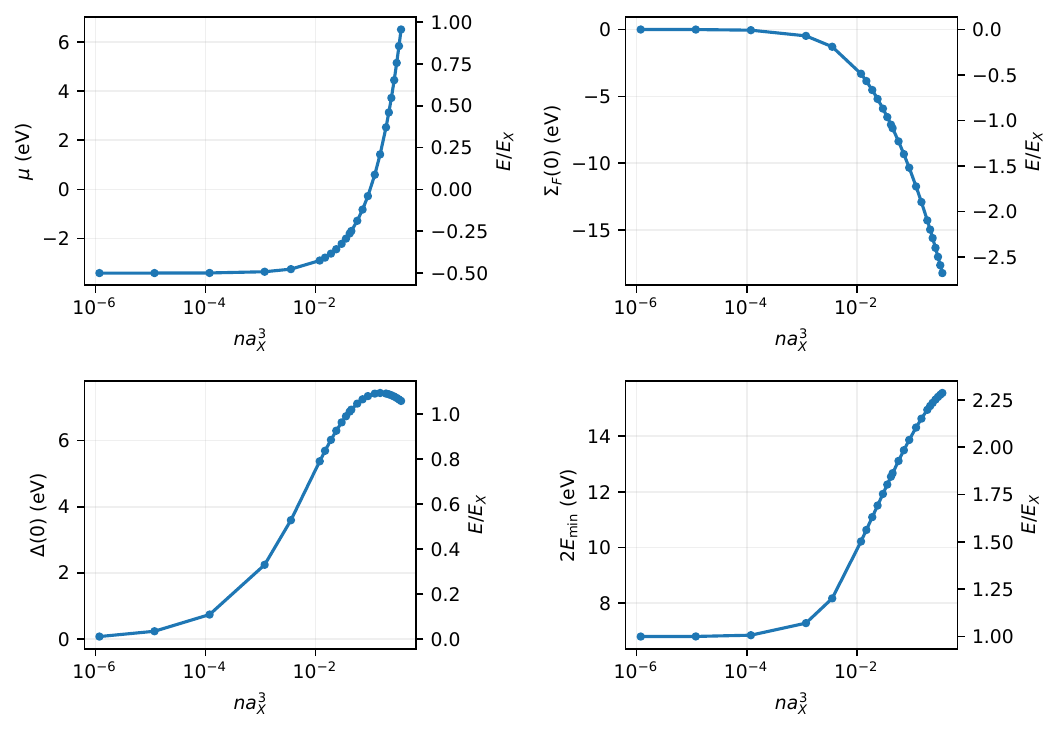}\caption{Calculated equilibrium parameters on grid B (grid definitions in Supplemental Table~\ref{sm:tab:grids}) versus $na_X^3$; left axes in eV for Ps, right axes in units of $E_X$. Densities count either species separately, including both spins.}\label{fig:eq}\end{figure*}

\begin{figure*}[!t]\includegraphics[width=.9\textwidth]{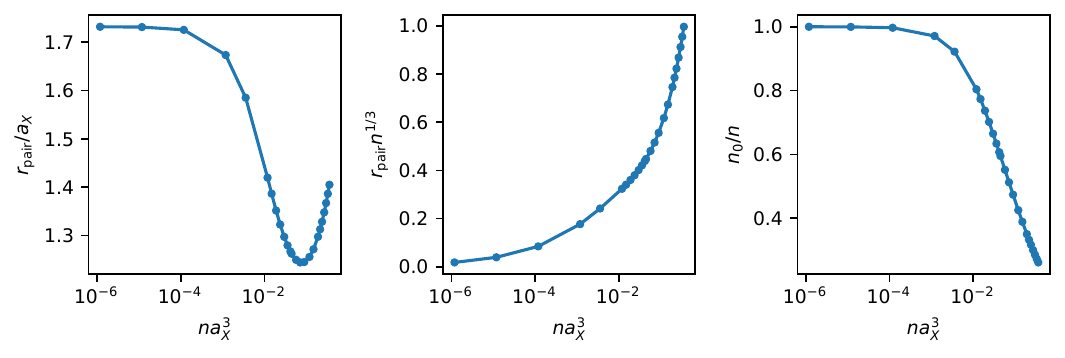}\caption{Pair size in units of $a_X$, overlap, and condensate-pair fraction obtained by quadrature of stored equilibria. Lines connect calculated points.}\label{fig:pair}\end{figure*}

\begin{figure*}[!t]\includegraphics[width=.92\textwidth]{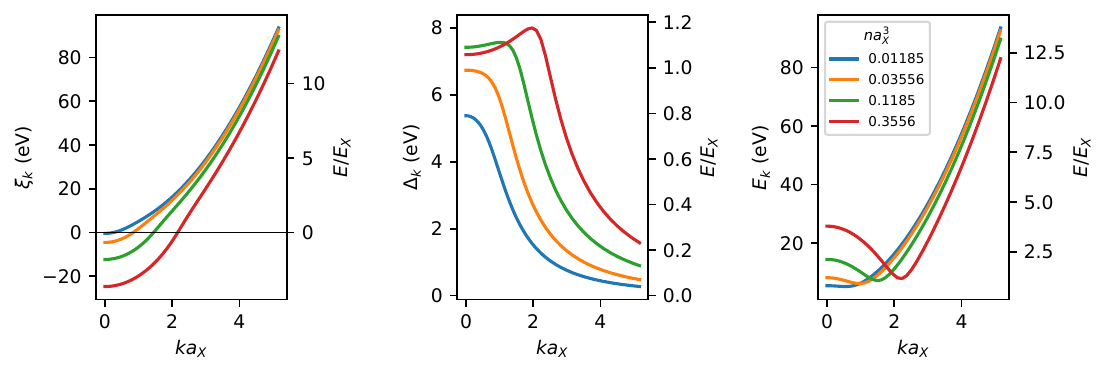}\caption{Quasiparticle structure versus $ka_X$ on grid B; the legend gives $na_X^3$, left axes are in eV for Ps and right axes in units of $E_X$. Exchange shifts $\xi_k$ substantially. The finite-$q$ continuum edge used in the response plots is $\min_k(E_{k+q/2}+E_{k-q/2})$, evaluated for each density rather than assumed constant.}\label{fig:qp}\end{figure*}

Figures~\ref{fig:eq}--\ref{fig:qp} show how the self-consistent paired state evolves with density. We label the grids by their radial and longitudinal point numbers $(N_r,N_z)$ and cylindrical cutoff $Ka_X$ (Supplemental Table~\ref{sm:tab:grids}); all of them share one longitudinal spacing except grid Z, which halves it.

\textit{Equilibrium fields.} Figure~\ref{fig:eq} illustrates the departure of the equilibrium state from the dilute bound-pair limit. At very low densities the chemical potential approaches $-E_X/2$, the exchange self-energy vanishes, and the pair-breaking threshold $2E_{\min}=2\min_kE_k$ approaches $E_X$. The gap initially grows as $\Delta(0)=E_X(32\pi na_X^3)^{1/2}$, as follows from the hydrogenic limit, Eq.~(\ref{eq:dilute_F}). However, already at $na_X^3=0.01185$ ($n=10^{22}\,\mathrm{cm}^{-3}$ for Ps), the exchange field reaches $\Sigma_F(0)\simeq-0.487E_X$, larger in magnitude than $\mu\simeq-0.425E_X$, and the pair-breaking threshold has increased to approximately $1.50E_X$. Thus, exchange and Pauli effects have become quantitatively important well before the system reaches the high-density BCS-like regime.

\textit{Pair structure.} Figure~\ref{fig:pair} provides a more direct measure of the limitations of a dilute composite-boson description. The pair radius initially approaches the hydrogenic value $\sqrt3\,a_X$, but decreases to $1.42a_X$ at $na_X^3=0.01185$; it reaches a minimum of $1.24a_X$ near $na_X^3\approx0.07$ and then grows again as $F_k$ concentrates around the Fermi momentum. Because $\nu_k(1-\nu_k)=F_k^2$, the condensate-pair fraction is $n_0/n=1-2\int_k\nu_k^2/n$, so its deficit directly measures the Pauli blocking of the constituents. At $na_X^3=0.01185$ it has fallen to $n_0/n=0.804$. At $na_X^3=0.03556$ ($3\times10^{22}\,\mathrm{cm}^{-3}$ for Ps) it decreases further to $0.634$, while at the highest density studied it is only $0.261$ and the pair-overlap parameter $r_{\rm pair}n^{1/3}$ approaches unity. These results show that substantial modifications of the internal pair structure occur well before the pair radius becomes comparable with the mean interpair separation.

\textit{Quasiparticles.} The changes in the quasiparticle spectrum, shown in Fig.~\ref{fig:qp}, support this conclusion. Whereas in the dilute limit the quasiparticle minimum occurs at $k=0$, it leaves $k=0$ near $na_X^3\approx0.005$ on the stored grid-B equilibria, and at $na_X^3=0.01185$ it has moved to $k_ma_X\simeq0.54$, even though the chemical potential remains negative. A more relevant indicator is the effective chemical potential $\mu_{\rm eff}=\mu-\Sigma_F(0)=-\xi(0)$, which becomes positive near $na_X^3\approx0.010$; because $\Delta_k$ decreases with $k$, the minimum leaves $k=0$ already before this point. With further increasing density the minimum shifts toward $k_F$ ($k_m/k_F=0.77$, $0.95$, $0.99$, and $1.00$ at the four densities of Fig.~\ref{fig:qp}, Supplemental Table~\ref{sm:tab:qzero}), and at $na_X^3=0.3556$ it occurs near $k_ma_X=2.19$. The evolution is governed by both the momentum-dependent pairing field and the large Fock self-energy; the sign of $\mu$ alone is therefore not a reliable indicator of the crossover regime.

\textit{Where the composite-boson description fails.} Two kinds of failure should be distinguished. The internal structure of the pairs departs from the isolated $1s$ pair: the condensate-pair fraction falls below unity, exchange shifts the quasiparticle energies, and pair breaking no longer costs $E_X$. Separately, the equation of state departs from that of a dilute gas of bosons with coupling $g$ (Sec.~\ref{sec:eos}). Table~\ref{tab:bec} quantifies both: its first four columns measure the pair structure, its last two the bosonic equation of state. For $na_X^3\lesssim10^{-4}$ ($n\lesssim10^{20}\,\mathrm{cm}^{-3}$ for Ps) the pair-structure and equation-of-state indicators of Table~\ref{tab:bec} deviate from their boson values by less than 1\%, and the pair overlap, whose dilute condition is $r_{\rm pair}n^{1/3}\ll1$, is $0.085$. At $na_X^3\approx10^{-3}$ ($10^{21}\,\mathrm{cm}^{-3}$) the equation of state is still that of the boson gas to 1\%, but the internal structure already deviates by 3--7\%: $n_0/n=0.97$, $2E_{\min}=1.07E_X$, and the $2s$ and $2p$ excitations lie 5--6\% above $\tfrac34E_X$ (Sec.~\ref{sec:atomic}). The description fails considerably for $na_X^3\approx5\times10^{-3}$--$10^{-2}$ [$(4$--$8)\times10^{21}\,\mathrm{cm}^{-3}$], where the pair overlap is $0.24$--$0.32$. At $na_X^3\simeq0.012$ the condensate-pair fraction has decreased to about $0.80$, indicating substantial Pauli-blocking and many-body corrections to the dilute paired state; exchange shifts the quasiparticle energies by half the binding energy, the threshold has risen to $1.5E_X$ and moved to finite momentum, and the $2p$ excitation lies 44\% above $\tfrac34E_X$. The equation of state is more robust, because these integrated quantities are less sensitive to the internal structure: $2\mu-\lambda_{\rm vac}$ falls below the dilute law $gn$ by 7\% at $na_X^3=0.012$ and by 27\% at $0.12$, and extrapolation of the dilute Bogoliubov formula overestimates the HFB sound velocity by approximately 7\% at $10^{22}\,\mathrm{cm}^{-3}$ and 14\% at $3\times10^{22}\,\mathrm{cm}^{-3}$ (Sec.~\ref{sec:eos}). In particular, treating all pairs as structureless, fully condensed bosons is no longer a quantitatively adequate approximation at densities of order $10^{22}\,\mathrm{cm}^{-3}$ for Ps. Despite this breakdown of the simple dilute-boson approximation, the highest-density state is not yet in the controlled weak-coupling BCS limit, since $\Delta(k_F)/E_F\simeq0.474$ (see below).
\begin{table*}[!t]\caption{Indicators of the breakdown of the composite-boson description: pair fraction $n_0/n$, exchange shift $-\Sigma_F(0)/E_X$, minimum pair-breaking energy $2E_{\min}/E_X$, pair overlap $r_{\rm pair}n^{1/3}$, chemical potential relative to the dilute law, $(2\mu-\lambda_{\rm vac})/(gn)$ with $g=13\pi E_Xa_X^3/3$, and sound velocity relative to the Bogoliubov value $c_{\rm Bog}=(gn/M)^{1/2}$. Structureless bosons give $1$, $0$, $1$, $\ll1$, $1$, and $1$. The first four columns are from grid B, the last two from the radial reference of Sec.~\ref{sec:eos}. For Ps, $na_X^3=1.185\times10^{-3}$ corresponds to $n=10^{21}\,\mathrm{cm}^{-3}$. Through the mapping of Sec.~\ref{sec:model}, the same values apply within HFB to the fully spin-polarized gas at half the tabulated density, except the overlap $r_{\rm pair}n^{1/3}$, which is smaller there by $2^{-1/3}$.}\label{tab:bec}
\setlength{\tabcolsep}{8pt}
\begin{tabular}{lcccccc}\hline
$na_X^3$&$n_0/n$&$-\Sigma_F(0)/E_X$&$2E_{\min}/E_X$&$r_{\rm pair}n^{1/3}$&$\frac{2\mu-\lambda_{\rm vac}}{gn}$&$\frac{c_s}{c_{\rm Bog}}$\\\hline
$1.19\times10^{-4}$&0.997&0.007&1.007&0.085&0.999&0.999\\
$1.19\times10^{-3}$&0.971&0.070&1.071&0.177&0.991&0.991\\
$3.56\times10^{-3}$&0.922&0.190&1.202&0.242&0.974&0.975\\
$0.0119$&0.804&0.487&1.502&0.324&0.929&0.936\\
$0.0356$&0.634&0.963&1.803&0.421&0.851&0.874\\
$0.119$&0.425&1.725&2.104&0.617&0.729&0.785\\
$0.356$&0.261&2.678&2.287&0.996&0.601&0.696\\\hline
\end{tabular}\end{table*}

\textit{Reference values and checks.} At $na_X^3=0.01185$ ($10^{22}\,\mathrm{cm}^{-3}$ for Ps) the radial reference gives $\mu\simeq-0.42501E_X$ ($-2.8913$ eV), $\Delta(0)\simeq0.78977E_X$ ($5.3727$ eV), and the energy per pair $-0.92333E_X$ ($-6.2813$ eV). These are grid extrapolations at $k_{\max}a_X=40$, not infinite-cutoff values. As an external check of the equilibrium we use the work of Comte and Nozi\`eres, who treated the same mean-field functional for equal-mass, unscreened electron--hole matter, including exchange, in the same units $a_X$ and $E_X$ \cite{Comte1982}. Our solutions reproduce their exact dilute expansions of the pair chemical potential to first and second order in density and of the pair excitation gap to first order, and our energy lies below their restricted variational interpolation at every compared density (Supplemental Sec.~\ref{sm:sec:cn}).

At $na_X^3=0.3556$ ($3\times10^{23}\,\mathrm{cm}^{-3}$) the grid-G equilibrium has $\mu=0.95590E_X$ ($6.50285$ eV) and $\Sigma_F(0)=-2.67748E_X$ ($-18.21446$ eV), hence $\xi(0)=-3.63338E_X$ ($-24.71732$ eV). The pair rms radius is about $1.406a_X$ ($0.14878$ nm), and the pair overlap is $0.996$. Despite this overlap, $\Delta(k_F)/E_F\simeq0.474$ is not small, and hence the system is not in an asymptotic BCS regime.

The lowest sampled eigenvalues of the stability matrix $S$ (Sec.~\ref{sec:tdhfb}) are positive at all tested nonzero momenta; the neutral phase zero mode at $q=0$ is treated separately (Supplemental Sec.~\ref{sm:sec:sumrules}). This supports local stability within the retained axisymmetric sector only, not thermodynamic stability against expansion (Sec.~\ref{sec:eos}), clustering, other spin phases, correlated electron--positron liquids, or non-axisymmetric fluctuations.

\section{Equation of state, self-binding, and sound}\label{sec:eos}
To place the paired branch thermodynamically, we have solved the uniform equations at 25 densities from $na_X^3=1.185\times10^{-6}$ to $0.3556$ ($10^{18}$ to $3\times10^{23}\,\mathrm{cm}^{-3}$ for Ps) on the radial double-cell quadrature, with the reference grid $N_k=1440$ cells and $k_{\max}a_X=40$. The functional and the Coulomb prescription are those of Sec.~\ref{sec:model}. Since the equilibrium is stationary on the constraint surface, $d\mathcal E/dn=2\mu$, and with $e=\mathcal E/n$ we obtain
\begin{equation}
P=n(2\mu-e)=n^2\frac{de}{dn},\qquad Mc_s^2=n\frac{d(2\mu)}{dn}.\label{eq:eos}
\end{equation}
Here $M=m_e^*+m_h^*=2m$ is the pair mass, so that $c_s^2=(n/m)\,d\mu/dn$; in natural units $Pa_X^3/E_X=\tilde n(2\tilde\mu-\tilde e)$ and $[\hbar c_s/(E_Xa_X)]^2=\tilde n\,d\tilde\mu/d\tilde n$. The first form of $P$ uses only the converged multiplier, whereas the second uses the energies of neighboring, independently converged equilibria (central differences at relative steps $1\%$ and $0.5\%$, Richardson combined). The identity $d\mathcal E/dn=2\mu$ holds to $1.8\times10^{-9}$ eV, and the two pressures agree to $3.3\times10^{-5}$ relative, on every grid and at every density. The same derivative fixes the long-wavelength neutral response, $\chi_{NN}(q\to0,0)=-2/(d\mu/dn)$ (Supplemental Sec.~\ref{sm:sec:sumrules}).

\begin{figure*}[!t]\includegraphics[width=.95\textwidth]{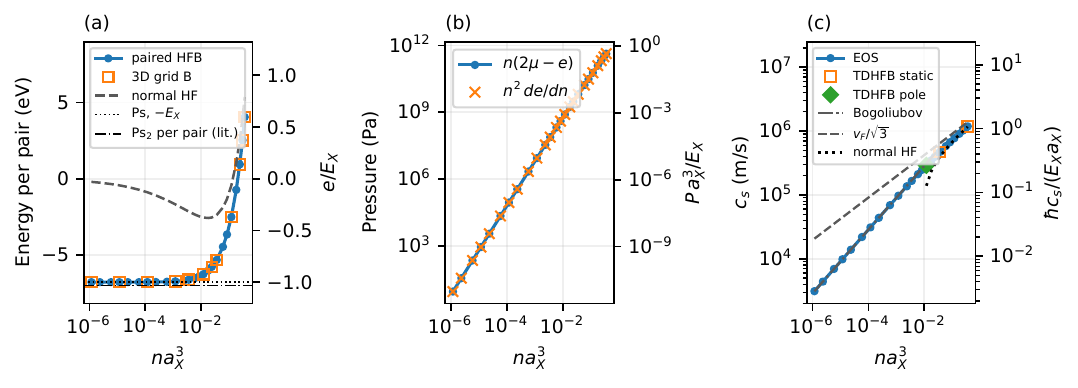}\caption{Equation of state of the paired branch versus $na_X^3$ on the radial reference grid ($N_k=1440$, $k_{\max}a_X=40$). Left axes: values for Ps; right axes: natural units. (a) Energy per pair, with three-dimensional grid-B equilibria (squares), the analytic normal Fock state, the two-body energy $-E_X$, and the literature Ps$_2$ energy per pair \cite{Bubin2006}. (b) Pressure from the multiplier, $n(2\mu-e)$, and from the energy derivative, $n^2de/dn$. (c) Sound velocity from $d\mu/dn$, compared with the independent TDHFB static response (squares, grids B and E) and the Goldstone pole at $na_X^3=0.01185$ (diamond), and with the Bogoliubov velocity for the fitted HFB pair coupling (indistinguishable from the data below about $na_X^3=10^{-3}$), $v_F/\sqrt3$, and the normal-Fock value (real only above $na_X^3=0.008714$). Lines through symbols connect calculated densities.}\label{fig:eos}\end{figure*}

\textit{No self-bound uniform phase.} As is seen from Fig.~\ref{fig:eos}(b), the pressure is positive at every density: $9.6\times10^{-12}$, $8.7\times10^{-4}$, and $0.468\,E_X/a_X^3$ at $na_X^3=1.185\times10^{-6}$, $0.01185$, and $0.3556$, respectively, i.e., $8.8$ Pa, $8.0\times10^8$ Pa, and $4.3\times10^{11}$ Pa for Ps. The energy per pair rises monotonically and stays above the two-body energy of the same grid, by $8.1\times10^{-6}E_X$ ($5.5\times10^{-5}$ eV) at the lowest density. Thus, within HFB the homogeneous paired branch has no zero-pressure density: it is not a self-bound liquid, and the states studied here require external confinement. Its energy per pair also lies above the nonrelativistic equal-mass four-body (Ps$_2$) energy per pair, $-1.032008E_X$ ($-7.020589$ eV) \cite{Bubin2006}, by $0.0320E_X$ ($0.218$ eV) at $na_X^3=1.185\times10^{-6}$ and $0.1087E_X$ ($0.739$ eV) at $0.01185$, after removal of the grid two-body error. A single pair amplitude cannot bind Ps$_2$, which requires four-body correlation. Hence molecular configurations are energetically favored in the dilute regime; the comparison says nothing about the kinetics of molecule formation. The unpaired Fock state does have an energy minimum, $-15E_X/(4\pi^2)=-0.3800E_X$ ($-2.585$ eV) per pair at $k_Fa_X=5/(2\pi)$, i.e., $na_X^3=0.01702$, but this minimum lies far above the paired branch [Fig.~\ref{fig:eos}(a)].

\textit{Sound across the crossover.} Since $d\mu/dn>0$ throughout, $c_s$ is real at all densities: $\hbar c_s/(E_Xa_X)=0.002846$, $0.2657$, and $1.083$ at $na_X^3=1.185\times10^{-6}$, $0.01185$, and $0.3556$, respectively, i.e., $3113$ m/s, $290680$ m/s, and $1.185\times10^6$ m/s for Ps [Fig.~\ref{fig:eos}(c)]. At $na_X^3=0.01185$ this value agrees with the TDHFB Goldstone pole ($290683$ m/s, Sec.~\ref{sec:goldstone}) to $1.0\times10^{-5}$. At $na_X^3=0.03556$ and $0.3556$, $d\mu/dn$ agrees to $2.6\times10^{-5}$ with the independent static $q\to0$ TDHFB response on the three-dimensional grids B and E. At the other densities no real-frequency pole search was made, and there $c_s$ is an equation-of-state result.

In the dilute limit we have $2\mu-\lambda_{\rm vac}=gn$, where $\lambda_{\rm vac}$ is the two-body eigenvalue of the same grid and $g=13\pi E_Xa_X^3/3=13.61E_Xa_X^3$ ($0.10977$ eV nm$^3$), equivalent to the dilute coefficient of Comte and Nozi\`eres \cite{Comte1982}. The sound then approaches the Bogoliubov velocity $\sqrt{gn/M}$ of a gas of pairs of mass $M$, agreeing to $0.2\%$ at $na_X^3=1.185\times10^{-6}$ and to $1\times10^{-5}$ at $1.185\times10^{-5}$. The implied pair--pair length $Mg/(4\pi\hbar^2)=2.166\,a_X$ characterizes the mean-field functional only. The physical Ps--Ps scattering length requires four-body correlation and is spin dependent, and therefore we do not compare the two.

On the dense side, $c_s/(v_F/\sqrt3)$ reaches only $0.856$ at $na_X^3=0.3556$. The relevant unpaired reference includes exchange. For the normal Fock state we have $\mu_N=E_F-Ck_F/\pi$, i.e., $\tilde\mu_N=(k_Fa_X)^2/2-2k_Fa_X/\pi$, whose compressibility is negative for $k_Fa_X<2/\pi$, i.e., below $na_X^3=8/(3\pi^5)=0.008714$ ($7.35\times10^{21}\,\mathrm{cm}^{-3}$), where its sound velocity $c_N$ is imaginary. At $na_X^3=0.3556$ we find $c_s/c_N=1.016$. Thus pairing makes the uniform branch compressible where the unpaired Fock state is mechanically unstable. At high density the sound approaches the exchange-renormalized normal-state value, not the free-fermion Anderson--Bogoliubov value. This crossover and the negative Fock compressibility below $na_X^3=0.0087$ are properties of the Hartree--Fock functional; correlation, which in the electron gas largely compensates the exchange contribution to the compressibility, is expected to change $c_s$ substantially at these densities.

Refining the radial grid ($N_k=720$--$2880$) and the cutoff ($k_{\max}a_X=20$--$80$) changes $c_s$ by at most $2.4\times10^{-4}$ and $P$ by at most $4.6\times10^{-4}$ relative. Absolute energies carry each grid's two-body error, and for this reason dilute quantities are measured from the same grid's $\lambda_{\rm vac}$. The three-dimensional grid-B equilibria differ from the radial ones by a uniform $-0.0011$ eV in $\mu$ and $-0.0023$ eV in $e$ ($-1.7\times10^{-4}E_X$ and $-3.3\times10^{-4}E_X$), which is the difference between the two grids' two-body energies. These are mean-field results for the restricted singlet branch; correlation corrections to $e$, $P$, and $c_s$ are not estimated.

\section{Collective excitation spectra}\label{sec:spectra}
\subsection{Atomic limit of the internal branches}\label{sec:atomic}
\begin{figure*}[!t]\includegraphics[width=.87\textwidth]{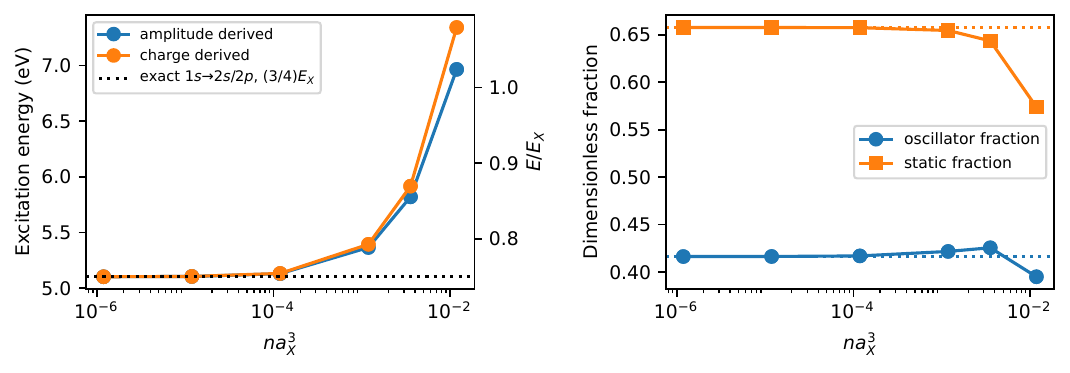}\caption{Tracked low-$q$ excitations and charge spectral fractions versus $na_X^3$; left energy axis in eV for Ps, right axis in units of $E_X$. Dotted lines are the analytic atomic benchmarks; the numerical points are not constrained toward them.}\label{fig:atom}\end{figure*}

Figure~\ref{fig:atom} follows the internal excitations of Sec.~\ref{sec:dilute} to finite density. The tracked even and charge-odd branches approach the hydrogenic energies of Eq.~(\ref{eq:dilute_levels}) with matching eigenvector overlaps, radial nodes, symmetry, and residues. Energy ordering alone would be insufficient, since a branch may cross an angular excitation. The dilute equilibrium satisfies $2\mu\to-E_X$ up to density corrections and finite-grid error. During the density continuation we fix the momentum at $qa_X=0.0176351$ ($q=0.16662763$ nm$^{-1}$ for Ps). Since $q/k_F$ grows on dilution, the atomic comparisons use $qa_X$ and take into account the recoil $\hbar^2q^2/(2M)=E_X(qa_X)^2/4$ of Eq.~(\ref{eq:dilute_levels}), with $M=2m$; separate low-$q$ extrapolations are given in Table~\ref{tab:charge}. Up to $na_X^3\approx10^{-4}$ both branches lie within 0.6\% of $\tfrac34E_X$, and the oscillator and static fractions of the charge branch agree with the hydrogenic values to 0.2\%. At $na_X^3=1.2\times10^{-3}$ the $2p$ and $2s$ energies are 5.7\% and 5.1\% higher, $0.793E_X$ and $0.789E_X$, while the two fractions change by less than 1.5\%. At $na_X^3=0.012$ the energies reach $1.08E_X$ and $1.02E_X$, 44\% and 36\% above the atomic value, and the oscillator and static fractions have decreased by 5\% and 13\%. The atomic description of the excitations thus fails in the same density range as that of the equilibrium (Table~\ref{tab:bec}). Besides the three principal branches followed here, the subgap spectrum contains the higher $\mathfrak np$ and $\mathfrak ns$ states, the s-wave Coulomb series of Sec.~\ref{sec:qzero}, and angular ($l\ge2$) internal excitations, the analogs of Bardasis--Schrieffer modes \cite{SunMillis2020,Xuan2026}; one of these approaches the even branch near $na_X^3=0.21$. In a spin-resolved treatment the spectrum also contains three gapless relative-spin Goldstone branches (Sec.~\ref{sec:goldstone}). Their vanishing commutator expectation values imply type-A Goldstone counting; a linear long-wavelength dispersion is expected for regular, nonzero spin stiffness and finite susceptibility, but has not been calculated here. Hyperfine coupling, absent here, would gap them in real Ps.

\subsection{Neutral pair-number Goldstone mode}\label{sec:goldstone}
\begin{figure*}[!t]\includegraphics[width=.87\textwidth]{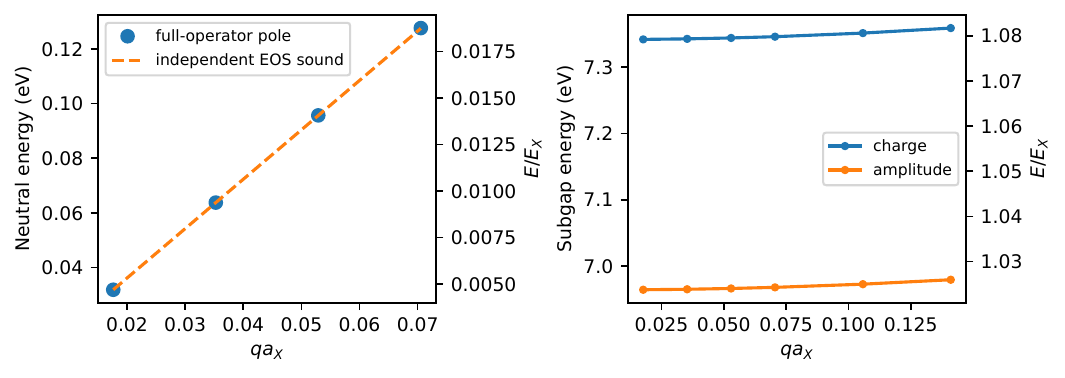}\caption{Neutral Goldstone dispersion and the charge-active and even subgap modes versus $qa_X$ at $na_X^3=0.01185$ on grid K; left axes in eV for Ps, right axes in units of $E_X$. All points are verified by the residuals of the full linearized equations. The Goldstone comparison uses an independent equation-of-state derivative.}\label{fig:disp}\end{figure*}

Under independent species phase rotations the pair amplitude transforms with $\theta_e+\theta_h$ and is invariant under the charge-difference rotation. Within the spin-symmetric pairing sector, the broken continuous symmetry is therefore the neutral total-number phase. The instantaneous Coulomb Hartree term acts in the charge channel and, in contrast to a charged superconductor, does not produce an Anderson--Higgs gap for this neutral pair. The neutral Goldstone branch discussed here belongs to the spin-symmetric pairing sector. The singlet order parameter also breaks the relative-spin rotations of $SU(2)_e\times SU(2)_h$ (Sec.~\ref{sec:model}), whose associated collective fluctuations are not included in the restricted QRPA calculation. Because exchange and pairing act within each paired block and only the direct term couples the two blocks, block-antisymmetric fluctuations, which form the $M_S=0$ triplet channel, carry no total number or charge density and obey exactly the present QRPA equations with $v_q\,\delta n_Z$ removed; by the residual diagonal $SU(2)$ symmetry the $M_S=\pm1$ partners are degenerate with them. This channel contains an exact relative-spin zero mode at $q=0$, copies of the charge-neutral s-wave branches, and a dipole branch without the depolarization shift, which as $q\to0$ is degenerate with the transverse partners of the charge-active branch (Sec.~\ref{sec:charge}). It is therefore computable within the present framework, but it has not been computed here. Since the direct term contributes a positive-semidefinite part to $S$, the stability of this channel is not implied by that of the computed one. At $na_X^3=0.01185$ the neutral sound velocity extrapolates to $0.265744\,E_Xa_X/\hbar$ ($290683$ m/s for Ps) on the refined response grid, compared with $290692$ m/s from the equation of state on the three-dimensional grid (dashed line in Fig.~\ref{fig:disp}) and $290680$ m/s from the radial reference of Sec.~\ref{sec:eos}.

\subsection{Charge-active internal branch}\label{sec:charge}
At $na_X^3=0.01185$ the low-$q$ charge branch lies near $1.0792E_X$ ($7.3415$ eV) and carries about $0.395$ of the charge kinetic (f) sum and $0.574$ of the static charge response; both fractions refer to this pole alone. Its residue scales as $q^2$. For a pole of energy $E_{2p}$ and charge-number residue $R_Z$, the kinetic-sum fraction is $E_{2p}R_Z/(2bnq^2)$ and the static fraction is $(-2R_Z/E_{2p})/\chi_{ZZ}(q,0)$, where $b=\hbar^2/(2m)=E_Xa_X^2/2$ and $\chi_{ZZ}(q,0)$ is obtained from an independent full resolvent.

This energy differs from the unpaired two-component plasma estimate, $0.7719E_X$ ($5.2514$ eV); the internally structured paired medium need not follow the unpaired-plasma formula. Instead, the branch connects to the dipole-active atomic excitation, whose energy stays finite in the dilute limit, while an unpaired plasma frequency vanishes with density. At finite density both the Coulomb restoring field and the internal structure enter the eigenproblem: since $R_Z\propto q^2$ and $v_q\propto q^{-2}$, their product stays finite as $q\to0$. Thus atomic ancestry does not exclude a collective Coulomb shift; it excludes only the identification of the branch through the unpaired-plasma formula.

Because $\mathbf q$ is along $z$ and only axisymmetric ($m=0$) fluctuations are computed, this branch is the longitudinal dipole excitation and includes the macroscopic Coulomb depolarization field. The transverse ($m=\pm1$) orbital partners have no such direct charge-density contribution in the long-wavelength nonretarded limit, but their excitation energies have not been calculated here. Consequently, the longitudinal--transverse splitting cannot be determined from the present spin-symmetric response. The two pole fractions fix the static charge response exactly, $-v_q\chi_{ZZ}(q,0)=16\pi na_X^3f_{2p}E_X^2/(p_{2p}E_{2p}^2)$, and hence the static dielectric constant of the condensate relative to $\epsilon_r$, $\epsilon_c=[1+v_q\chi_{ZZ}]^{-1}$: we find $\epsilon_c=1.07$ and $1.54$ at $na_X^3=1.2\times10^{-3}$ and $0.012$, the former in agreement with the dilute value $1+4\pi n\alpha$, $\alpha=\tfrac92a_X^3$.

The independently integrated full charge spectrum at $na_X^3=0.01185$ satisfies the kinetic f-sum to about $1.0\times10^{-4}$ on the refined grid, with frequency-quadrature and tail errors included. This test is distinct from the equal-time commutator test. The density evolution is given in Table~\ref{tab:charge}: as the density decreases, the pole fractions approach $0.41619672$ and $0.65769358$, with the finite-grid deviations left visible.
\begin{table}[!t]\caption{Charge-active branch on grid B: low-$q$ extrapolated energy $E_{2p}$ (eV for Ps, and in units of $E_X$), pole kinetic-sum fraction $f_{2p}$, and fraction $p_{2p}$ of the independently computed static charge response. The extrapolation does not enforce the atomic values $E_{2p}=\tfrac34E_X$, $f=0.41620$, $p=0.65769$.}\label{tab:charge}\begin{tabular}{rrrrr}\hline $na_X^3$&$E_{2p}$ (eV)&$E_{2p}/E_X$&$f_{2p}$&$p_{2p}$\\\hline
$1.1855\times10^{-6}$&5.101640&0.749927&0.416275&0.657748\\
$1.1855\times10^{-5}$&5.104374&0.750329&0.416336&0.657727\\
$1.1855\times10^{-4}$&5.131598&0.754331&0.416932&0.657514\\
$1.1855\times10^{-3}$&5.393006&0.792757&0.421649&0.654562\\
$1.1855\times10^{-2}$&7.341527&1.079185&0.394976&0.573825\\
\hline\end{tabular}
\end{table}

\subsection{Even internal-state tracking}
At $na_X^3=0.01185$ the even branch has a low-$q$ intercept of $1.02375E_X$ ($6.9644$ eV) and energy $1.02383E_X$ ($6.96497$ eV) at the fixed momentum of Table~\ref{tab:mode} ($q/k_F\approx0.025$). We track it through the full eigenvectors $(X,Y)$ and probe residues rather than by always selecting the lowest energy. Near $na_X^3=0.2134$ ($1.8\times10^{23}\,\mathrm{cm}^{-3}$) two close even eigenvalues exchange individual gap-probe weight under radial refinement; their combined weight changes by about $0.0585\%$, and the minimum squared overlap of the two-dimensional projectors is $0.99982$. The angular analysis shows substantial scalar and $l=4$ content. The cylindrical cutoff has only $D_{\infty h}$ symmetry, and a direct test of the discretized operator at this density (Supplemental Sec.~\ref{sm:sec:rotation} and Table~\ref{sm:tab:cylrotation}) shows nonzero $l=0\leftrightarrow l=4$ couplings even at $q=0$, where they are forbidden by rotational invariance. Their measured scale, $0.3$--$2$ meV, is comparable to the $0.6$--$1.5$ meV splitting of the near-degenerate doublet, and they persist when the equilibrium fields are replaced by isotropized profiles. At the finite momentum used in our calculations, direct physical mixing between these angular sectors is expected to begin at fourth order in $q$. Using the estimated momentum-shell width $\kappa a_X\simeq0.5$, the expansion parameter is $q/\kappa\simeq0.035$, suggesting physical couplings of order $10\,\mu$eV for characteristic energy coefficients of a few eV, well below the observed doublet splittings. Although this estimate is not a rigorous bound on the mode-specific coupling, it strongly indicates that the observed redistribution of angular character is predominantly a discretization artifact rather than physical hybridization. The principal $2s$-derived excitation is supported independently by its high-cutoff refinement (Sec.~\ref{sec:precision}) and by the spherically symmetric radial calculation at $q=0$, which agrees with the finite-$q$ energies to $2.3$ meV (Sec.~\ref{sec:qzero}).

\section{Higgs-like amplitude dynamics}\label{sec:higgs}
\subsection{Probes and diagnostics}
The amplitude and phase probes have a momentum profile parallel to the equilibrium gap, $f_\Delta=\Delta/\|\Delta\|$, with the inner product $(f,g)=a_X^3\int_k f^*g$. In terms of the Nambu Pauli matrices $\tau_i$ (distinct from the spin matrix $\sigma_y$ of the singlet ansatz), the vertices are $U_A=f_\Delta\tau_x$ and $U_P=f_\Delta\tau_y$. The internal-$2s$ probe is the normalized atomic $2s$ profile with its gap-parallel component removed, multiplied by $\tau_x$. The gauge is fixed by the real equilibrium gap.

In order to distinguish a global gap deformation from a radial internal excitation, we define $w_c=|F|^2/\int_k|F|^2$, $h_A=\delta\Delta_A/\Delta$, and
\begin{equation}
\mathcal A_c=\frac{|\int_k w_c h_A|^2}{\int_k w_c|h_A|^2},\qquad
f_A=\frac{\int_k w_c|h_A|^2}{\int_k w_c(|h_A|^2+|h_P|^2)}.
\end{equation}
For a uniform relative deformation of the gap $\mathcal A_c=1$, while for the exact atomic $2s$ state $\mathcal A_c=1/12$ and $f_A=1/2$. An unweighted alignment would obscure this distinction. The fraction $f_A$ refers only to the induced pairing-field power, not to the full eigenvector or the total spectral weight. Both quantities measure the collective character; neither is a universal definition of a Higgs particle.

At high density $w_c$ is concentrated in a shell around $k_m$, so $\mathcal A_c$ approaches unity for any $h_A$ that varies slowly across the shell; by itself it therefore does not single out a mode (Sec.~\ref{sec:qzero}). A uniform relative deformation, $\delta\Delta_A=c\Delta_k$, rescales the whole gap profile, including the coefficient of its $k^{-2}$ tail, at fixed shape. A change of density along the equilibrium branch also reshapes the profile: writing $\Delta_k(n)=D(n)\varphi_k(n)$, we have $\partial\Delta_k/\partial\ln n=(\partial\ln D/\partial\ln n)\Delta_k+D\,\partial\varphi_k/\partial\ln n$. We therefore also use the density-tangent overlap
\begin{equation}
\mathcal T_n=\frac{|\int_k w_ch_A^*g_n|^2}{\int_k w_c|h_A|^2\int_k w_c|g_n|^2},\qquad g_n=\frac{\partial_{\ln n}\Delta}{\Delta},\label{eq:tangent}
\end{equation}
which measures how closely the mode resembles a quasistatic displacement along the equilibrium branch. In the dilute limit $g_n\to\tfrac12$ is uniform and $\mathcal T_n=\mathcal A_c$. Thus $\mathcal A_c$ measures a coherent modulation of the existing gap shape, and $\mathcal T_n$ the resemblance to a change of density.

\subsection{Density evolution of the 2s-derived branch}
\begin{figure*}[!t]\includegraphics[width=.94\textwidth]{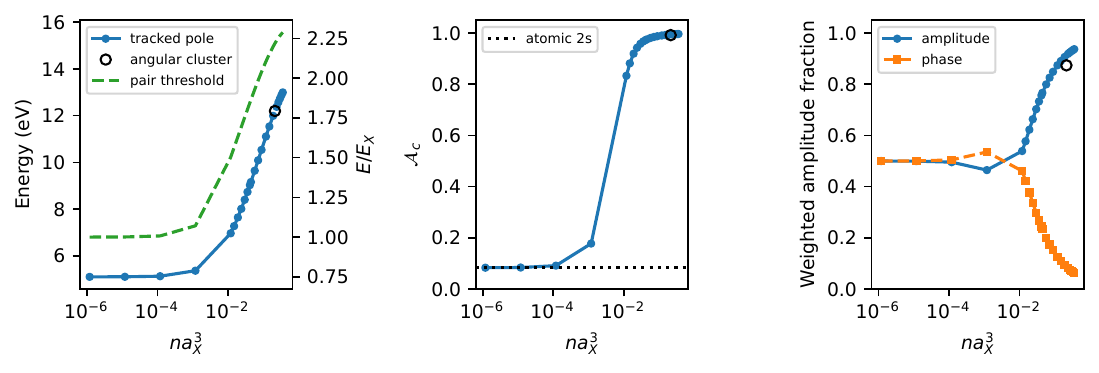}\caption{Evolution of the tracked even branch versus $na_X^3$ on grid B at $qa_X=0.0176351$: energy (eV for Ps, right axis in units of $E_X$), pair-breaking threshold, condensate-weighted uniform-gap alignment, and amplitude fraction. Open symbols mark the angular cluster near $na_X^3=0.2134$, whose redistribution of mode character between its members is predominantly a discretization artifact (Sec.~\ref{sec:spectra}). The low-density atomic calibration is distinct from the high-density collective character.}\label{fig:character}\end{figure*}

The evolution on grid B is shown in Table~\ref{tab:mode} and Fig.~\ref{fig:character}. As is seen, between $na_X^3=0.01185$ and $0.3556$, $\mathcal A_c$ rises from $0.833$ to $0.996$ and $f_A$ from $0.539$ to $0.937$, while the mode remains $0.38$--$0.52\,E_X$ ($2.6$--$3.5$ eV) below the pair-breaking threshold.

The density-tangent overlap evolves differently (Supplemental Table~\ref{sm:tab:tangent}). At $na_X^3=0.01185$, $\mathcal T_n=0.925$ exceeds $\mathcal A_c=0.833$: the mode follows the equilibrium density tangent more closely than a pure rescaling. At $0.03556$ the two nearly coincide, $\mathcal T_n=0.964$ and $\mathcal A_c=0.967$. At $0.1185$ and $0.3556$ the order is reversed, $\mathcal T_n=0.82$ and $0.60$ against $\mathcal A_c=0.990$ and $0.996$. The mode thus approaches a fixed-shape modulation of the existing gap within the condensate-weighted momentum region, whereas a change of density moves the condensate shell with $k_F$ and reshapes the gap. We obtain $g_n$ from three- and five-point derivatives in $\ln n$ of saved grid-B equilibria, which give $\mathcal T_n$ values differing by at most $0.003$; since $q/k_F=0.008$--$0.025$, the comparison of the finite-$q$ mode with a homogeneous static derivative is meaningful as a profile diagnostic, although it does not by itself establish the $q\to0$ limit.

At $na_X^3=0.3556$ the finer grid G gives $E_H=1.911369E_X$ ($13.00275$ eV), $0.37615E_X$ ($2.55886$ eV) below its threshold, with the full residual $3.05\times10^{-8}$ eV and unit norm $X^\dagger X-Y^\dagger Y=1$. Grid E, with the same cutoff and fewer radial points, gives $12.99818627$ eV, i.e., a change of $0.00456$ eV ($6.7\times10^{-4}E_X$). The grid-G amplitude residue is $449.5464$ nm$^{-3}$; E and G differ by about $0.163\%$ at matched cutoff and momentum, which is not an infinite-cutoff error bar. On G we obtain $\mathcal A_c=0.99615$ and $f_A=0.93693$: the mode has atomic origin and collective amplitude character. Its phase component remains finite, and the independent amplitude--phase cross responses contain a regular background, so that suppression of the phase pole residue does not remove the phase response everywhere.
\begin{table}[!t]\caption{Principal even excitation on grid B at fixed momentum $qa_X=0.0176351$: energy $E_H$ (eV for Ps, and in units of $E_X$), distance below the pair-breaking threshold $E_{th}$, condensate-weighted uniform-gap alignment $\mathcal A_c$, and amplitude fraction $f_A$. Full residuals are below $1.1\times10^{-8}$ eV. Finer-grid values at $na_X^3=0.3556$ are given in the text and in Supplemental Table~\ref{sm:tab:finalconv}.}\label{tab:mode}\begin{tabular}{rrrrrr}\hline
$na_X^3$&$E_H$ (eV)&$E_H/E_X$&$(E_{th}-E_H)/E_X$&$\mathcal{A}_c$&$f_A$\\\hline
0.01185&6.96497&1.02383&0.47855&0.83300&0.53906\\
0.03556&8.73480&1.28399&0.51910&0.96692&0.73260\\
0.1185&11.10499&1.63240&0.47217&0.99020&0.87382\\
0.3556&12.99291&1.90992&0.37735&0.99615&0.93677\\
\hline\end{tabular}
\end{table}

\subsection{Precision of the isolated subgap excitation}\label{sec:precision}
\begin{figure*}[!t]\includegraphics[width=.94\textwidth]{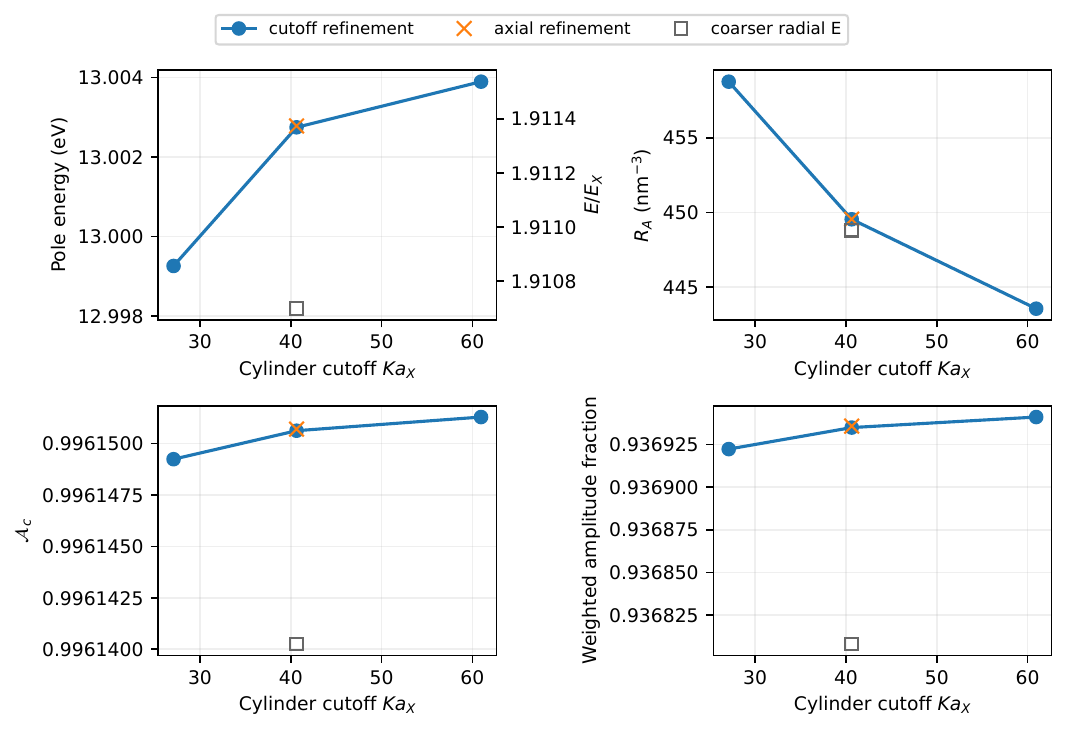}\caption{Convergence of the principal pole at fixed $na_X^3=0.3556$ and $qa_X=0.0176351$ versus the cylinder cutoff $Ka_X$. The cutoff sequence F/G/U increases radial resolution at fixed longitudinal spacing; crosses mark the matched-cutoff longitudinal refinement (Z), and open squares show the coarser radial grid E at the cutoff of G. Lines connect calculated points. The residue retains ultraviolet sensitivity although the energy and weighted character are stable.}\label{fig:finalconv}\end{figure*}

Let us now refine the principal pole at fixed density $na_X^3=0.3556$, fixed $qa_X$, and either fixed cutoff or fixed longitudinal spacing (Fig.~\ref{fig:finalconv}). Doubling the longitudinal grid from 4608 to 9216 points at the grid-G cutoff (G$\to$Z) changes the pole energy by $3.4\times10^{-5}$ eV and the gap-probe residue by $0.0012\%$. The squared overlap of the full eigenvectors is $1-8\times10^{-10}$, the induced-gap overlap exceeds $1-10^{-10}$, and the full residual is $3\times10^{-8}$ eV.

Raising the cutoff $Ka_X$ from $27.09$ (F) through $40.63$ (G) to $60.95$ (U) at fixed longitudinal spacing, we find that the energy changes from G to U by $0.00115$ eV ($1.7\times10^{-4}E_X$). On U we obtain $E_H=1.911537E_X$ ($13.003896$ eV), the pair-breaking threshold $2.287606E_X$ ($15.562234$ eV), and the full residual $3.9\times10^{-8}$ eV. The squared common-domain eigenvector and induced-gap overlaps are $0.99998748$ and $0.99999698$. Almost all of the eigenvector norm lies in the common domain, but this domain retains only $98.644\%$ of the unweighted induced-gap norm of U; hence the overlap does not bound the induced field on the infinite domain.

The weighted character is stable: on U, $\mathcal A_c=0.996151$ and $f_A=0.936941$. In contrast, the absolute normalized-gap residue changes from $449.5464$ (G) to $443.5604$ nm$^{-3}$ (U), i.e., by $-1.332\%$. This change comes almost entirely from the normalization: the squared gap norm grows by $1.391\%$, whereas the unnormalized gap-probe residue numerator grows by only $0.041\%$ and a fixed Gaussian control probe (Supplemental Sec.~\ref{sm:sec:cutoff}) changes by $0.016\%$. We apply no analytic tail correction or infinite-cutoff extrapolation. Therefore our amplitude-character conclusion rests on the stable weighted diagnostics, while the absolute strengths are reported as finite-cutoff values. These are measured refinement differences, not rigorous continuum error bars.

\begin{figure*}[!t]\includegraphics[width=.86\textwidth]{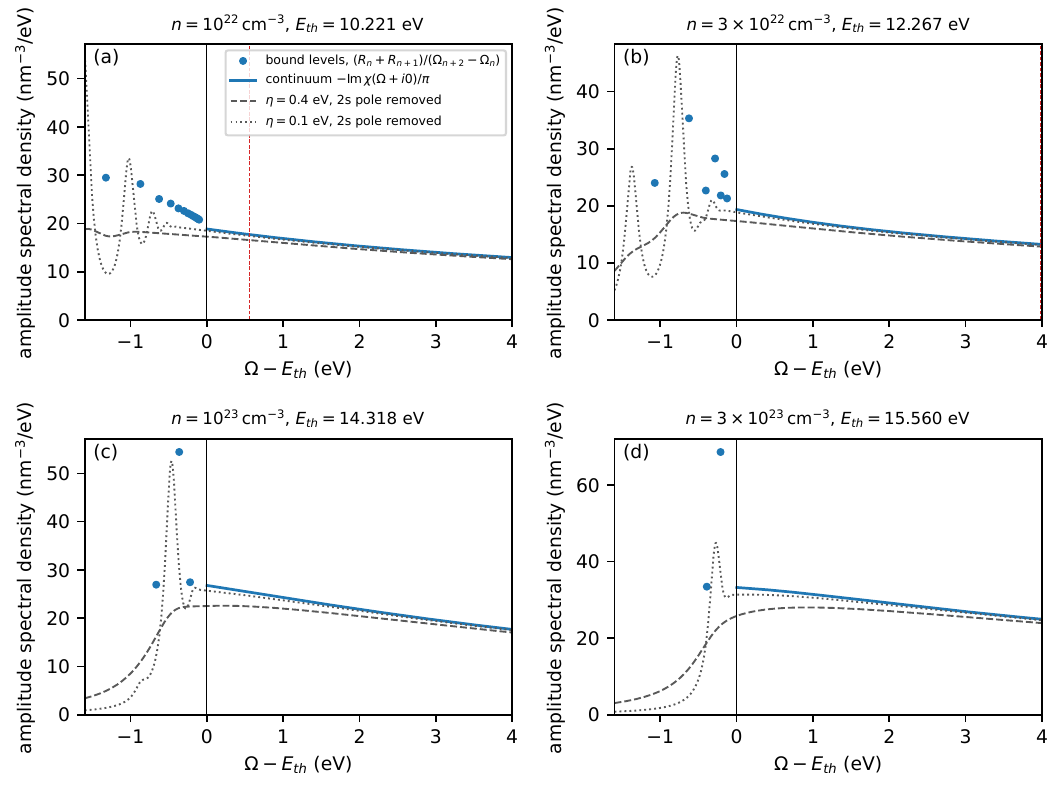}\caption{Amplitude spectral density at $q=0$ from the radial reduction, near the pair-breaking threshold at $na_X^3=0.01185$, $0.03556$, $0.1185$, and $0.3556$ (panels a--d; panel titles give the Ps densities $10^{22}$--$3\times10^{23}\,\mathrm{cm}^{-3}$). Energies in eV for Ps; divide by $E_X=6.803$ eV for natural units. Points: parity-paired oscillator density of the converged bound levels below $E_{th}$. Solid: $-\mathrm{Im}\,\chi_{AA}(\Omega+i0)/\pi$ from the contour continuation, with $\eta=0$. Dashed and dotted: the same radial response with the $2s$ pole removed and $\eta=0.4$ and $0.1$ eV. The vertical lines in (a) and (b) mark the $k=0$ branch point $2E_0$. Spherical cutoff $k_{\max}a_X=40$, 3000 cells.}\label{fig:qzero}\end{figure*}
\subsection{Complementary continuum: qualitative scope}
For the retarded continuum we fix $\eta=0.4$ eV ($0.059E_X$) and subtract the verified pole,
\begin{equation}
\chi_{AA}(z)=R_H\left[(z-E_H)^{-1}-(z+E_H)^{-1}\right]+\chi_{AA}^{\rm comp}(z),
\end{equation}
using the independently normalized residue $R_H$ rather than a fitted line shape. The complementary part $\chi^{\rm comp}$ contains other bound modes as well as continuum weight. The rank-640 reduced response models on grids E and G were completed, but both fail our strict full-vector training-residual criterion; independent held-out resolvents and comparisons on a common frequency grid are reported in Supplemental Sec.~\ref{sm:sec:algorithms}. Above threshold the complex E/G differences reach about $14\%$ at sampled energies, and the radial refinement G/H still leaves about $6\%$ at the highest sampled energy; some cross responses are more sensitive.

A further cutoff error is shared by all grids: from the leading tail $\Delta_k\sim\Gamma/k^2$ we estimate that about $3.8\%$ of the gap norm lies outside the matched cylindrical cutoff; no tail correction is applied to any response. The refinements of the isolated pole above neither resolve the complementary continuum nor bound its absolute strength at infinite cutoff. Consequently, at finite $q$ neither a separate threshold Higgs pole nor a physical continuum width is established; finite-grid real Ritz levels and broadened maxima are insufficient for either conclusion. The $q=0$ case is treated in Sec.~\ref{sec:qzero}.

\subsection{Zero-momentum radial amplitude response}\label{sec:qzero}
At $q=0$ the isotropic sector of the QRPA equations reduces exactly to a radial integral equation. With $c_k=\xi_k/E_k$ and $s_k=\Delta_k/E_k$, the mode energies satisfy $\Omega^2\in\mathrm{spec}(PQ)$, where $P=2E-A$, $Q=2E-(cAc+sAs)$, and $A$ is the angular-averaged Coulomb kernel of the gap equation (Supplemental Sec.~\ref{sm:sec:qzero}). Here $P\,s=0$ is the gap equation, and hence the Goldstone mode is exact on every grid. The charge-difference (Nambu identity) component decouples at $q=0$, so that this sector, and everything in this subsection, depends only on $m_r$ when the condition of Sec.~\ref{sec:model} holds. The reduction reproduces the full radial QRPA eigenvalues and amplitude response to $10^{-10}$. Since the problem is one-dimensional, we solve it on graded meshes of up to 3000 cells. To reach $\eta=0$ and the second sheet, we deform the radial integration onto complex contours and continue the equilibrium fields with them. On the physical sheet the contour response reproduces the real-axis response, and $\chi_{AA}(\Omega+i0)$ changes by less than $2\times10^{-5}$ between contours and between meshes. The $2s$-derived mode at $q=0$ lies at $1.02389$, $1.28411$, $1.63273$, and $1.91129\,E_X$ ($6.96535$, $8.73557$, $11.10724$, and $13.00219$ eV) for $na_X^3=0.01185$, $0.03556$, $0.1185$, and $0.3556$, respectively. These values are within $2.3$ meV ($3.4\times10^{-4}E_X$) of the most refined finite-$q$ values (grid B, and grid G at $na_X^3=0.3556$; grid B gives $9$ meV less there), and $\mathcal A_c$ and $f_A$ agree with Table~\ref{tab:mode} to four or five digits.

Below the threshold $E_{th}=2\min_k E_k$ the s-wave spectrum contains, besides the $2s$ mode, a series of bound pair-breaking states that accumulates at $E_{th}$; the asymptotic analysis below shows that it is infinite, and the calculation computes its lowest levels (64 at $na_X^3=0.01185$, of which the lowest 16 are converged to $2\%$ of their binding). Near the minimum we have $2E_k\simeq E_{th}+\beta(k-k_m)^2$. In this region the s-wave Coulomb kernel behaves as $-(C/\pi)\ln|k-k'|$, which for $k_m>0$ is the momentum-space form of a one-dimensional Coulomb potential; for $k_m=0$ it is the three-dimensional one. Therefore the levels approach $E_{th}-R/(\mathfrak n-\delta)^2$ with $R=C^2/(4\beta)$, i.e., $R/E_X=E_Xa_X^2/\beta$. In the dilute limit $\beta=E_Xa_X^2$, so that $R=E_X$ and the levels are the atomic $\mathfrak ns$ states. The kernel is logarithmic only near the shell, so the quantum defects $\delta$ are set by short-range structure and are not predicted by this argument. For $k_m>0$ the levels form two series, even and odd about $k_m$, with different defects, and the deep even ground level of the strictly one-dimensional Coulomb problem \cite{Loudon1959} is regularized by the finite shell and the departure of the kernel from its logarithmic form; we therefore extract the effective Rydberg constant from same-parity spacings of the shallow levels. The converged levels follow this law: their effective Rydberg constant agrees with $C^2/(4\beta)$ to within $10\%$ (deviations from $-5\%$ to $+9\%$) at the six densities studied. As is seen from Fig.~\ref{fig:qzero}, their oscillator density joins $-\mathrm{Im}\,\chi_{AA}(\Omega+i0)/\pi$ at threshold to within $5$--$11\%$ for $na_X^3\le0.03556$, as for an Elliott--Sommerfeld edge \cite{Elliott1957}. For $na_X^3\ge0.01185$ the series carries $2$--$11\%$ of the inverse-moment amplitude spectral weight, and the $2s$ mode carries $50$--$66\%$. Above threshold the spectral density is finite and decreases smoothly.

\textit{Null test of the alignment diagnostic.} We have evaluated $\mathcal A_c$ and $f_A$ for the next three bound s-wave levels above the $2s$ mode (Supplemental Table~\ref{sm:tab:null}). At $na_X^3=0.01185$ they give $\mathcal A_c=0.36$--$0.44$ and $f_A=0.33$--$0.34$, far below the $2s$ values. At $na_X^3=0.3556$ the levels alternate between dark and bright in the amplitude channel: levels 2 and 4 have $\mathcal A_c<0.004$ and negligible amplitude residue, but level 3 has $\mathcal A_c=0.975$ and $f_A=0.879$, close to the $2s$ mode. A large $\mathcal A_c$ therefore does not by itself distinguish the $2s$-derived mode at high density. What distinguishes it is weight and binding: its amplitude residue is $38$ times that of this level, it carries most of the inverse-moment amplitude spectral weight, and it lies $0.38E_X$ below the threshold, whereas this level lies only $0.28$ eV ($0.04E_X$) below it. This differs from contact-interaction BCS--BEC models, in which the amplitude response is tied to the pair-breaking continuum: in weak coupling it does not define a sharp mode \cite{Cea2015}, it mixes with the phase as particle--hole symmetry is lost toward the BEC side \cite{Engelbrecht1997}, and on the BCS side the collective branch is a resonance within the continuum \cite{Kurkjian2019}. With the long-range attraction, the amplitude mode and the Coulomb series are bound below the threshold.

\textit{Second-sheet search.} We search the region $0<\mathrm{Re}\,\Omega-E_{th}<0.88E_X$ ($6$ eV), above the rotated cuts. Four contours with different angles and widths yield no complex eigenvalue common to all of them, and the modulus of the continued $\chi_{AA}$ is featureless there.

Thus, at $q=0$ the threshold region holds a Coulomb series and, within the searched second-sheet region, no additional resonance, and the broadened maxima of the complementary response near $E_{th}$ stem from this series.

\section{Discussion and conclusions}\label{sec:concl}
We have presented a conserving HFB/TDHFB theory of the bare Coulomb-paired fluid that provides a quantitatively testable connection between atomic internal excitations and many-body collective response. Within the restricted singlet HFB/TDHFB branch and for any equal-mass system at the same $na_X^3$ we have the following (the Ward identities, continuity, the Goldstone condition, the f-sum rule, the exact dilute expansions of Comte and Nozi\`eres and the agreement of the Goldstone velocity with the EOS to $1.0\times10^{-5}$ are all checks on the implementation rather than results):
\begin{enumerate}
\item The charge-active branch connects to the $2p$ state and its dilute dipole and polarizability fractions tend to the exact hydrogenic values.
\item The results establish $na_X^3\sim10^{-2}$ as the scale at which the dilute composite boson approximation begins to break down quantitatively: it holds to 1\% for $na_X^3\lesssim10^{-4}$, but for $na_X^3\approx5\times10^{-3}$ to $10^{-2}$ the pair fraction drops to 0.8, the exchange shifts the quasiparticle energies by half the binding energy and the pair breaking minimum moves to finite momentum. Pairing persists, and the system remains far from the asymptotic weak-coupling BCS limit; the equation of state stays close to the boson-gas form to higher density.
\item The uniform paired branch has positive pressure at all densities in the range $na_X^3=1.185\times10^{-6}$ to $0.3556$ and is not self-bound. Its sound velocity is in agreement with the TDHFB response, going over to Bogoliubov sound of the pair gas at low density and tending to the exchange-renormalized normal state value at high density (this latter being a property of the Hartree--Fock functional).
\item The $2s$-derived even branch remains bound below the pair-breaking threshold at all densities considered and for $na_X^3\ge0.01185$ carries $50$--$66\%$ of the inverse moment amplitude spectral weight at $q=0$. At high density the gap deformation within the condensate weighted momentum region becomes a nearly constant shape modulation of the gap magnitude ($\mathcal A_c=0.996$), increasingly different from the variation of the gap with density ($\mathcal T_n=0.60$). Its energy and weighted character are stable under both longitudinal and cutoff refinement.
\item\label{it:qzero} At $q=0$ there is no second resonance in the radial response near the pair-breaking threshold in the second-sheet region that we searched. A Coulomb series of bound pair-breaking states (infinite according to the asymptotic analysis) accumulates at the threshold, and the continuum above it has no second-sheet pole in the region probed by four contours.
\end{enumerate}
These results support a Higgs-like amplitude interpretation of the $2s$-derived mode, based on its weight and binding below threshold; its fixed-shape character is shared with other amplitude-bright s-wave levels and does not, by itself, single out the mode. The interpretation does not imply a pure, symmetry-decoupled Higgs mode. If the gapped condition of Sec.~\ref{sec:model} holds, the equilibrium and equation-of-state results and item~\ref{it:qzero} carry over to unequal masses; the finite-momentum results do not, and remain to be computed for $m_e^*\ne m_h^*$.

Open problems remain. The absolute normalized-gap residue is cutoff-sensitive, and the finite-$q$ continuum has not been grid-converged. Therefore, at finite $q$, the dispersion of the Coulomb series, any threshold resonance, physical damping, and second-sheet continuation remain undetermined. If the paired medium has a finite static long-wavelength dielectric constant, its screened interaction retains a Coulomb tail and therefore supports an infinite Rydberg-like series, with a renormalized accumulation scale. Determining this dielectric response and the resulting bound-state spectrum requires a self-consistent screening calculation beyond the present bare-Coulomb approximation. The positive finite-grid stability matrix supports stability only in the tested axisymmetric ($m=0$), spin-symmetric sector; the $m=\pm1$ and triplet-channel fluctuations, where competing spin phases would appear, are not tested. Bare HFB omits correlations and competing molecular or spin phases; in particular, the branch lies above the Ps$_2$ threshold at all densities studied, and, within the spin-independent model, the singlet-paired branch is degenerate with symmetry-related two-block triplet-paired branches; physical para--ortho distinctions require spin-dependent interactions and annihilation, which are absent here. The relative-spin collective modes of the singlet condensate are not computed. Natural next steps are spin-resolved pairing and short-distance correlations, unequal masses at finite momentum, and, for Ps, annihilation; any annihilation estimate lies outside this collisionless calculation.

\begin{acknowledgments}
The work was supported by the Science Committee of the Republic of Armenia.
\end{acknowledgments}
\section*{Data availability}
The source code, compact data underlying the figures and tables, plotting scripts, lightweight validation tests, reproduction commands, and SHA-256 checksums are deposited in Zenodo (DOI: \href{https://doi.org/10.5281/zenodo.24837276}{10.5281/zenodo.24837276}). A separate archive in that record supplies the grid-G input arrays for the targeted Z and U isolated-pole refinements, which can be rerun. All figures are regenerated from the saved data, and the table fragments reproduce the saved printed values; they are not independent reruns of every calculation. The package independently recomputes the hydrogenic benchmarks, the Comte--Nozi\`eres checks, and small-grid finite-$q$ and radial HFB/QRPA tests of the field, Ward, Goldstone, and sum-rule identities. The three-dimensional density scans, the radial equation-of-state scan, the rank-640 response models, and the radial contour calculations are represented by their saved results, with provenance and checksums recorded in the package; their full production arrays are not included.\par
\bibliographystyle{apsrev4-2}
\bibliography{references_f}

\clearpage
\onecolumngrid
\begin{center}\textbf{\large Supplemental Material}\\[4pt]
Atomic-to-collective evolution of subgap excitations in three-dimensional Coulomb-paired fermion condensates\end{center}
\setcounter{section}{0}\setcounter{equation}{0}\setcounter{figure}{0}\setcounter{table}{0}
\renewcommand{\thetable}{S\arabic{table}}
\renewcommand{\thefigure}{S\arabic{figure}}
\renewcommand{\theequation}{S\arabic{equation}}
% unique hyperref anchors, so links do not collide with the article's numbers
\renewcommand{\theHsection}{S\arabic{section}}
\renewcommand{\theHtable}{S\arabic{table}}
\renewcommand{\theHfigure}{S\arabic{figure}}
\renewcommand{\theHequation}{S\arabic{equation}}

\section{Scope and units}
The calculation describes an equal-mass, homogeneous paired branch with total spin zero; hyperfine coupling and annihilation, which split para- and ortho-Ps, are not included. All response sources retain the two-block spin normalization.

\textit{Natural units.} Results are presented in the effective Bohr radius $a_X=4\pi\epsilon_0\epsilon_r\hbar^2/(m_re^2)$ and energy $E_X=\hbar^2/(2m_ra_X^2)$ of main-text Eq.~(\ref{eq:units}), with $C=e^2/(4\pi\epsilon_0\epsilon_r)=2E_Xa_X$, dimensionless momenta $ka_X$, $qa_X$, and densities $na_X^3$. For equal masses the dimensionless problem depends on $na_X^3$ alone, with $qa_X$ and $\Omega/E_X$ entering only as arguments of the response, so a result for positronium ($\epsilon_r=1$, $m_e^*=m_h^*=m_e$) at a given $na_X^3$ applies, after rescaling by the system's own $a_X$ and $E_X$, to any equal-mass system with a static dielectric constant. Table~\ref{sm:tab:units} lists the natural units, their Ps values, and the Ps densities used in the calculations.

\textit{Units of the saved data.} The codes work for Ps in nm and eV: densities per species including both spins, $10^{21}\,\mathrm{cm}^{-3}=1\,\mathrm{nm}^{-3}$. Hence $v_q$ has units eV nm$^3$, $\Sigma$ and $\Delta$ have units eV, momenta have units nm$^{-1}$, the measure $\int_k=\int d^3k/(2\pi)^3$ has units nm$^{-3}$, and a density susceptibility has units nm$^{-3}$ eV$^{-1}$. The longitudinal current vertex in energy units has units eV nm (division by $\hbar$ gives a velocity); each current index changes the susceptibility units by nm, giving nm$^{-2}$ for one index and eV nm$^{-1}$ for two. Residues carry one additional power of energy. To convert to natural units, divide energies by $E_X$, momenta by $a_X^{-1}$, densities and residues in nm$^{-3}$ by $a_X^{-3}$, and density susceptibilities by $(E_Xa_X^3)^{-1}$; pressures in Pa are divided by $E_X/a_X^3$ and velocities by $E_Xa_X/\hbar$.

Physical constants in the saved production calculations are CODATA 2018 values as supplied by SciPy 1.10.1. SciPy 1.15 and later use CODATA 2022 by default; for example, the tabulated Bohr radius changes by approximately $6.8\times10^{-10}$ relative, whereas the Hartree energy expressed in eV changes by approximately $2.6\times10^{-13}$ relative. These differences are negligible compared with the numerical convergence uncertainties of the physical results, but the pinned environment should be used to reproduce the exact saved decimals and regression checks. The codes use $a_X=2a_0$ with the tabulated Bohr radius, which equals the definition above to $1.2\times10^{-9}$ relative. The equation-of-state and refinement calculations use $E_X=6.80284655$ eV and the remaining calculations $6.80284657$ eV; this $3\times10^{-9}$ relative difference is negligible compared with the numerical convergence uncertainties of the reported observables. The numerical data supporting the figures and tables are preserved in the reproducibility package and identified by SHA-256 checksums. The corresponding unit-conversion factors are also saved in the package.
\begin{table}[!htbp]\caption{Natural units with their positronium values (left), and the Ps densities of the calculations in units of $a_X^{-3}$ (right). Densities count either species, including both spins.}\label{sm:tab:units}
\begin{tabular}{lll}\hline Quantity&Natural unit&Positronium ($\epsilon_r=1$, $m_e^*=m_h^*=m_e$)\\\hline
Length&$a_X=4\pi\epsilon_0\epsilon_r\hbar^2/(m_re^2)$&0.1058354 nm $=2a_0$\\
Energy&$E_X=\hbar^2/(2m_ra_X^2)$&6.80284655 eV $=E_h/4$\\
Coupling&$C=e^2/(4\pi\epsilon_0\epsilon_r)$&$2E_Xa_X$\\
Momentum&$a_X^{-1}$&9.448631 nm$^{-1}$\\
Density (per species)&$a_X^{-3}$&$8.4354\times10^{23}$ cm$^{-3}$\\
&$na_X^3$ at $n=10^{21}$ cm$^{-3}$&1.185478$\times10^{-3}$\\
Pressure&$E_X/a_X^3$&$9.1941\times10^{11}$ Pa\\
Velocity&$E_Xa_X/\hbar$&$1.09385\times10^{6}$ m/s $=\alpha c/2$\\
Time&$\hbar/E_X$&$9.6755\times10^{-17}$ s\\
Pair coupling&$E_Xa_X^3$&8.064623$\times10^{-3}$ eV nm$^3$\\
\hline\end{tabular}
\qquad\begin{tabular}{rr}\hline $n$ (cm$^{-3}$, Ps)&$na_X^3$\\\hline
$10^{18}$&$1.1855\times10^{-6}$\\
$10^{19}$&$1.1855\times10^{-5}$\\
$10^{20}$&$1.1855\times10^{-4}$\\
$10^{21}$&$1.1855\times10^{-3}$\\
$10^{22}$&$1.1855\times10^{-2}$\\
$3.0\times10^{22}$&$3.5564\times10^{-2}$\\
$10^{23}$&$1.1855\times10^{-1}$\\
$1.8\times10^{23}$&$2.1339\times10^{-1}$\\
$3.0\times10^{23}$&$3.5564\times10^{-1}$\\
\hline\end{tabular}
\end{table}

\section{Numerical grids}
All calculations use the same axisymmetric cylindrical discretization (Sec.~\ref{sm:sec:quad}). Table~\ref{sm:tab:grids} lists the grids referred to in the main text. Except for Z, every grid has the same longitudinal spacing $h$, so that the physical momentum $q=mh$ is identical across grids; Z halves $h$ and uses $m=2$.
\begin{table}[!htbp]\caption{Grid definitions: radial points $N_r$, longitudinal points $N_z$, cylindrical cutoff $Ka_X$ (equal radial and longitudinal cutoffs), and the principal even-pole energy at $na_X^3=0.3556$ and $qa_X=0.0176351$ ($q=0.1666276267$ nm$^{-1}$ for Ps) where computed. Grid H provides seven full amplitude-source response columns only.}\label{sm:tab:grids}
\begin{tabular}{lrrrrl}\hline
Grid&$N_r$&$N_z$&$Ka_X$&$E_H$ (eV)&Use\\\hline
K&112&3072&27.088&--&dispersion at $na_X^3=0.01185$; charge-residue scaling\\
B&160&3072&27.088&12.992910&density scans: equilibrium, quasiparticle and mode-character figures; Tables~I--III\\
F&240&3072&27.088&12.999261&cutoff sequence\\
E&192&4608&40.631&12.998186&radial refinement; continuum\\
G&320&4608&40.631&13.002748&reference high-density grid; continuum\\
H&448&4608&40.631&--&continuum radial check\\
Z&320&9216&40.631&13.002782&longitudinal refinement of G\\
U&400&6912&60.947&13.003896&cutoff sequence\\
\hline\end{tabular}
\end{table}

\section{Spin contractions and variational fields}
The positive species is labeled $h$ (the positron for Ps). The occupation is diagonal in spin, $\langle c^\dagger_{ak\sigma}c_{ak'\sigma'}\rangle=\delta_{kk'}\delta_{\sigma\sigma'}\nu_{ak}$. Choose $\langle h_{-k\downarrow}e_{k\uparrow}\rangle=F_k$; the partner block has the opposite singlet sign, which a block gauge change removes. Wick contraction of the normal-ordered Coulomb energy produces the direct charge energy, same-species exchange, and the attractive interspecies anomalous energy. Because normal interspecies coherence is absent, there is no interspecies normal Fock contraction. The two spins cancel the factor $1/2$ of the interaction in each exchange term, whereas the two paired blocks give $-2\int F^*\mathcal C F$.

For real equilibrium fields,
\begin{equation}
\delta(\mathcal E-\mu n_N)=2\sum_a\int_k(\epsilon_k-\mu+\Sigma_a)\delta\nu_a-4\mathop{\rm Re}\int_k\Delta^*\delta F,
\end{equation}
where $\Sigma_a=-\mathcal C\nu_a$ and $\Delta=\mathcal C F$. The BdG matrix is $h=\xi\tau_z-\Delta\tau_x$, and its occupied projector $R=(1-h/E)/2$ gives $\nu=(1-\xi/E)/2$ and $F=\Delta/(2E)$. The number equation is $n=2\int_k\nu$ for each species, so the total particle number density is $2n$ and the energy per pair is $\mathcal E/n$. An extra spin factor in the exchange terms, or a further division of the pair energy by two, would be incorrect.

The anomalous-density radius is $r_{\rm pair}^2=\int|\nabla F|^2/\int|F|^2$, and the two-block condensed-pair density is $n_0=2\int|F|^2$. The ratio $n_0/n$ is a pair fraction, not a spin-triplet multiplicity. At $na_X^3=0.01185$ the quadrature of the exported equilibrium reproduces the stored fraction $0.8040597458$.

\section{Unequal masses: HFB equations and what carries over}\label{sm:sec:unequal}
All calculations in this work are for $m_e^*=m_h^*$. This section states the general HFB equations and the exact consequences of the mass ratio; none of it is a new numerical result. Let
\begin{equation}
x_e=\frac{m_r}{m_e^*}=\frac{m_h^*}{m_e^*+m_h^*},\quad x_h=1-x_e,\quad \lambda=x_e-x_h=\frac{m_h^*-m_e^*}{m_e^*+m_h^*},
\end{equation}
so that $\epsilon_{e,k}=x_eE_XK^2$, $\epsilon_{h,k}=x_hE_XK^2$, and $\epsilon_{e,k}+\epsilon_{h,k}=E_XK^2$ with $K=ka_X$. The functional is main-text Eq.~(\ref{eq:energy}). Its variation gives $\Sigma_a=-\mathcal C\nu_a$ and $\Delta=\mathcal C F$ as before, with $\xi_{a,k}=\epsilon_{a,k}-\mu_a+\Sigma_a(k)$. For one paired block, $\Psi_k=(e_{k\uparrow},h^\dagger_{-k\downarrow})^T$,
\begin{align}
h_k&=\xi^-_k\,I+\xi^+_k\tau_z-\Delta_k\tau_x,\qquad \xi^\pm_k=\tfrac12(\xi_{e,k}\pm\xi_{h,k}),\\
\xi^+_k&=\tfrac12E_XK^2-\bar\mu+\tfrac12(\Sigma_e+\Sigma_h),\qquad \xi^-_k=\tfrac12\lambda E_XK^2-\mu^-+\tfrac12(\Sigma_e-\Sigma_h),
\end{align}
with $\bar\mu=(\mu_e+\mu_h)/2$ and $\mu^-=(\mu_e-\mu_h)/2$. The eigenvalues of $h_k$ are $\xi^-_k\pm E_k$, $E_k=[(\xi^+_k)^2+\Delta_k^2]^{1/2}$, so the quasiparticle excitation energies are $E_k\pm\xi^-_k$. At $T=0$:
\begin{itemize}
\item \textit{Gapped case.} If $E_k>|\xi^-_k|$ for all $k$, the occupied projector is $R_k=\tfrac12[1-(\xi^+_k\tau_z-\Delta_k\tau_x)/E_k]$, independent of $\xi^-$. Then $\nu_{e,k}=\nu_{h,k}=\tfrac12(1-\xi^+_k/E_k)$ and $F_k=\Delta_k/(2E_k)$, hence $\Sigma_e=\Sigma_h$, $n_e=n_h$, and $\xi^-_k=\tfrac12\lambda E_XK^2-\mu^-$. The equations for $(\xi^+,\Delta)$ and the number equation are those of the equal-mass case, with $\epsilon_k\to E_XK^2/2$ and $\mu\to\bar\mu$. In units of $a_X$ and $E_X$ the equilibrium fields, the energy per pair (because $\epsilon_e+\epsilon_h$ is mass independent), $\bar\mu$, and the pressure $P=n(2\bar\mu-e)$ are therefore identical to the equal-mass values at the same $na_X^3$.
\item \textit{Condition.} A gapped balanced state exists if some $\mu^-$ satisfies $\max_k(\tfrac12\lambda E_XK^2-E_k)<\mu^-<\min_k(\tfrac12\lambda E_XK^2+E_k)$. Because $E_k\to E_XK^2/2$ at large $K$ and $|\lambda|<1$, the bound fails, if at all, only near the minimum of $E_k$. If no such $\mu^-$ exists, one quasiparticle branch becomes negative in a momentum shell and the balanced state has $\nu_e\ne\nu_h$ there (a breached-pair state), which this work does not treat. We have not evaluated the condition for any mass ratio; it can be evaluated from the saved equal-mass equilibria.
\item \textit{Zero-momentum response.} At $q=0$ the term $\xi^-_kI$ commutes with every Nambu matrix, and the charge-difference component $\mathrm{tr}\,D$ of each cell is conserved and produces only a field proportional to $I$. It therefore decouples, as in the equal-mass case, and the remaining linearized dynamics involves only $\xi^+$, $\Delta$, and the kernel. The $q=0$ spectrum and amplitude response (Sec.~\ref{sm:sec:qzero}) are then mass-ratio independent in natural units.
\item \textit{Sound.} Galilean invariance gives the hydrodynamic relation $Mc_s^2=n\,d(2\bar\mu)/dn$ with $M=m_e^*+m_h^*$. In natural units $[\hbar c_s/(E_Xa_X)]^2=4x_ex_h\,\tilde n\,d\tilde\mu/d\tilde n$, i.e., the equal-mass velocity at the same $na_X^3$ multiplied by $2\sqrt{m_e^*m_h^*}/(m_e^*+m_h^*)$. For equal masses this relation agrees with the TDHFB Goldstone pole (main text); for unequal masses the pole has not been computed.
\item \textit{Finite momentum.} For $q\ne0$, $h_pD-Dh_{p-q}$ retains $(\xi^-_p-\xi^-_{p-q})D$, which couples the number and charge channels; the pair recoil is $\hbar^2q^2/(2M)$, and the electron and positive-species vertices in the relative coordinate become $e^{ix_e\mathbf q\cdot\mathbf r}$ and $e^{-ix_h\mathbf q\cdot\mathbf r}$ instead of $e^{\pm i\mathbf q\cdot\mathbf r/2}$. The finite-$q$ dispersions, residues, and continuum results of the main text therefore hold only for equal masses. The internal hydrogenic energies and the $1s\to2p$ oscillator and polarizability fractions are mass independent.
\end{itemize}

\section{Coulomb quadrature: energy before response}\label{sm:sec:quad}
Exact azimuthal integration for axisymmetric fields that depend on the polar angle gives
\begin{equation}
\bar v(k,u;p,v)=\frac{4\pi C}{\sqrt{(k^2+p^2-2kpuv)^2-4k^2p^2(1-u^2)(1-v^2)}},
\end{equation}
with measure $p^2dp\,dv/(4\pi^2)$. The implementation samples the equivalent cylindrical coordinates $\rho=k\sqrt{1-u^2}$ and $z=ku$:
\begin{equation}
V(\rho,\rho',s)=\frac{4\pi C}{\sqrt{[(\rho-\rho')^2+s^2][(\rho+\rho')^2+s^2]}}.
\end{equation}
This is exact for axisymmetric fields; it is not an angular average of the fluctuating fields. Gauss nodes $x_i$ give $\rho_i=K_r x_i^2$ and radial weights $b_i=\rho_i(d\rho_i/dx)w_{x_i}/(4\pi^2)$. The longitudinal spacing is $h$, the weights are $w_i=b_i h$, and transfer differences are taken as minimum-image cyclic differences. The external momentum $q=mh$ is an exact longitudinal shift, so no boundary clamping or interpolation is required. The periodic kinetic band has a wrap boundary whose effect is removed only by cutoff convergence.

For a symmetric off-diagonal kernel define
\begin{align}
Q_h[f]&=\sum_i w_iJ_i|f_i|^2-\frac12\sum_{i\ne j}w_iw_jV_{ij}|f_i-f_j|^2,\\
(Af)_i&=J_if_i+\sum_{j\ne i}w_jV_{ij}(f_j-f_i).
\end{align}
$Af$ is the exact discrete gradient of $Q_h$, so weighted self-adjointness follows from the energy rather than from an imposed symmetrization. The diagonal $d_i=J_i-\sum_{j\ne i}w_jV_{ij}$ corrects the integrated error for a constant source; nonconstant fields still require refinement. The self-cell term is evaluated independently,
\begin{align}
J(\rho)&=\frac{C}{\pi^2}\int_0^{2\pi}d\theta\left[B\arctan\frac{K_z}{B}+\frac{K_z}{2}\log(1+B^2/K_z^2)\right],\\
B&=-\rho\cos\theta+\sqrt{K_r^2-\rho^2\sin^2\theta},
\end{align}
with its angular quadrature refined separately. The prescription introduces no screening and does not restore the excluded uniform direct charge.

The parent bilocal energy is
\begin{align}
\mathcal E_h={}&2\langle\epsilon,\nu_{e,0}+\nu_{h,0}\rangle_w
-\sum_q\{Q_h[\nu_{e,q}]+Q_h[\nu_{h,q}]+2Q_h[F_q]\}\nonumber\\
&+\tfrac12\sum_{q\ne0}v_q|n_{Z,q}|^2,
\end{align}
where normal Hermiticity relates $\nu_{a,-q}(p-q)=\nu_{a,q}(p)^*$. The same operator $A$ acts on every normal and anomalous field. The TDHFB mean field is the derivative of this discrete energy with respect to the generalized density matrix, $h[R]=\partial(\mathcal E_h-\mu n_N)/\partial R$ \cite{RingSchuck1980,BlaizotRipka1986}. The induced field of the linearized equations, and hence the QRPA matrices $\mathsf A$ and $\mathsf B$ of main-text Eqs.~(\ref{eq:qrpa}) and (\ref{eq:AB}), are therefore second derivatives of $\mathcal E_h$; they are fixed before any response kernel is constructed, as a conserving approximation requires \cite{BaymKadanoff1961,Baym1962}. (The sans-serif QRPA matrices are distinct from the Coulomb operator $A$ defined above.)

\section{Bilocal fermionic contractions and the QRPA matrices}
For $\Psi_p=(e_p,h^\dagger_{-p})^T$ with $p=k+q/2$, define $D_{ij}=\delta\langle\Psi_j^\dagger(p-q)\Psi_i(p)\rangle$. Explicitly,
\begin{align}
D_{11}&=\delta\langle e^\dagger_{k-q/2}e_{k+q/2}\rangle,\\
D_{12}&=\delta\langle h_{-k+q/2}e_{k+q/2}\rangle,\\
D_{21}&=\delta\langle e^\dagger_{k-q/2}h^\dagger_{-k-q/2}\rangle,\\
D_{22}&=\delta\langle h_{-k+q/2}h^\dagger_{-k-q/2}\rangle
=-\delta\langle h^\dagger_{-k-q/2}h_{-k+q/2}\rangle.
\end{align}
The hole sign follows from anticommutation; at $q=0$ the identity term has zero variation. The two anomalous entries involve opposite Fourier components, so imposing a pointwise conjugation at fixed $q$ would be incorrect. Real-time fluctuations satisfy $D_{-q}(p-q,t)=D_q(p,t)^\dagger$, and their positive- and negative-frequency partners retain this relation. With $\rho(q)=\sum c^\dagger_{k+q}c_k$, the matrix contracts the response at $-q$ to a source at $q$.

Reflecting the positive-species loop variable gives the common interaction variation $K_qD=-AD-v_q\delta n_Z I$, with $\delta n_N=2\sum w\,\mathrm{tr}(\tau_zD)$ and $\delta n_Z=-2\sum w\,\mathrm{tr}D$. Without the probe, the linearized TDHFB equation [main-text Eq.~(\ref{eq:tdhfb_linear})] reads
\begin{equation}
\Omega D=h_+D-Dh_-+K_q[D]R_--R_+K_q[D],\label{sm:eq:lin}
\end{equation}
retaining all four matrix entries, i.e., both densities and the complex pairing field. Linearizing the idempotency $R^2=R$ gives $R_+D+DR_-=D$, which is equivalent to
\begin{equation}
D=R_+D(1-R_-)+(1-R_+)DR_-.
\end{equation}
The two components multiply $|o,+\rangle\langle u,-|$ and $|u,+\rangle\langle o,-|$; they are the amplitudes $y$ and $x$ of main-text Eq.~(\ref{eq:tdhfb_xy}). The code stores $X=\sqrt w\,x$ and $Y=\sqrt w\,y$, which excludes rotations within the occupied or unoccupied subspaces. Species conjugation in this axisymmetric block acts as
\begin{equation}
(\mathcal C_qD)(\rho,p_z)=-\tau_yD(\rho,q-p_z)^T\tau_y ,
\end{equation}
an involution that commutes with the linearized equations of the balanced state. Number and pairing sources are C-even and charge is C-odd; this exact species symmetry is distinct from the approximate particle--hole symmetry near a Fermi surface. Corresponding branches on different grids are identified by overlaps of the full eigenvectors, reconstructed as matrices $D$, not of bare quasiparticle coordinates. In the variables $(X,Y)$ the linearized equations take the QRPA form of main-text Eq.~(\ref{eq:qrpa}), whose matrix is $\sigma_zS$ with $\sigma_z=\mathrm{diag}(1,-1)$ and the real symmetric stability matrix $S=\bigl(\begin{smallmatrix}\mathsf A&\mathsf B\\\mathsf B&\mathsf A\end{smallmatrix}\bigr)$. If $S>0$, $\sigma_zS$ is similar to the symmetric matrix $S^{1/2}\sigma_zS^{1/2}$, so all frequencies are real and occur in pairs $\pm\Omega_j$ \cite{thouless1960,thouless1961}. A sampled minimum eigenvalue of $S$ is evidence within that discretization, not a continuum lower bound or a test of omitted spin and angular sectors.

\section{Independent longitudinal vertices and Ward tests}\label{sm:sec:ward}
Let $T_N=\tau_z$ and $T_Z=-I$. A local phase generator produces $S_T=TR_--R_+T$, and covariance of the interaction gives
\begin{equation}
K_qS_T=T h_{{\rm int},-}-h_{{\rm int},+}T.
\end{equation}
Inserting $D=S_T$ into the right-hand side of Eq.~(\ref{sm:eq:lin}) therefore cancels all interaction contributions:
\begin{equation}
h_+S_T-S_Th_-+K_q[S_T]R_--R_+K_q[S_T]=S_{(\epsilon_+-\epsilon_-)\tau_zT}.
\end{equation}
The independently derived current vertex in energy units is $U_j=(\epsilon_+-\epsilon_-)\tau_zT/q$: the band secant at the cyclic boundary and the parabolic current elsewhere. Vertex corrections come from the induced Fock and pairing fields; no current is defined by forcing a residual to vanish. For random fluctuations of the form of main-text Eq.~(\ref{eq:tdhfb_xy}) we evaluate the trace of $T$ times the right-hand side of Eq.~(\ref{sm:eq:lin}), summed with $2w$, and compare it with $q\,2\sum w\,\mathrm{tr}(U_jD)$, separately for number and charge; this is the discrete form of main-text Eq.~(\ref{eq:continuity}) at $U=0$. Removing the induced fields produces clear failures (relative defects $0.17$ for number and $3.4\times10^{-5}$ for charge on grid E).

With a probe $U_B$, main-text Eq.~(\ref{eq:continuity}) gives for the response functions
\begin{equation}
z\chi_{NB}-q\chi_{jB}=2\sum w\,\mathrm{tr}(T_Ns_B),\qquad s_B=U_BR_--R_+U_B.
\end{equation}
The contact term vanishes for commuting density probes but can be nonzero for pair probes. Some full solutions have relative current defects of about $3\times10^{-5}$ for very small signals, while the Ward remainder of the discretized equations is about $10^{-12}$; the projection of the equation residual bounds this difference. We therefore do not quote these responses as passing at the $10^{-7}$ relative level.

The neutral Goldstone solution is generated directly as $D_G=i[\tau_z/2,R]$; covariance and stationarity imply that it solves Eq.~(\ref{sm:eq:lin}) with $\Omega=0$. The excluded uniform charge mode is treated separately, and this test alone does not establish the finite-$q$ identities.

\section{Sum rules, thermodynamics, and restricted stability}\label{sm:sec:sumrules}
Let $b=\hbar^2/(2m)=E_Xa_X^2/2$ and $E=\hbar\omega$. For density $n$ per species,
\begin{equation}
\int_0^\infty dE\,E[-\mathrm{Im}\chi_{NN}(E+i0)/\pi]=2bnq^2.
\end{equation}
The equal-time double commutator is twice this, $4bnq^2$; calling the latter the positive-frequency integral would introduce a factor-two error. The same result holds for the dimensionless charge $Z$, and the electric-charge response is multiplied by $e^2$. The discrete double commutator is evaluated independently as $4\sum_iw_i\nu_i[\epsilon_{i+q}+\epsilon_{i-q}-2\epsilon_i]$. Pair probes do not obey this density-sum normalization.

A common external potential $U$ shifts both chemical potentials by $-U$, giving $\chi_{NN}(q\to0,0)=-2/(d\mu/dn)$ and $c_s^2=(n/m)\,d\mu/dn$ [main-text Eq.~(\ref{eq:eos}) with pair mass $M=2m$], with the derivative taken from neighboring independently converged equilibria. At $na_X^3=0.3556$ the grid-E derivative is $0.02661287$ eV nm$^3$ ($3.2999E_Xa_X^3$), giving $\chi=-75.15161$ nm$^{-3}$ eV$^{-1}$; the discrepancy with the inverse low-$q$ static response is about $1.10\times10^{-6}$. No separate grid-G equation of state was computed. A correct integrated moment does not by itself establish the local continuum shape. A C-even response omits the C-odd charge channel, so its vanishing charge signal is not the physical charge f-sum.

A scan of the lowest eigenvalue of the stability matrix $S$ on grid E, over all retained sectors, gives a positive normalized minimum of about $8.40\times10^{-5}$ with eigen-residual below $7\times10^{-15}$. This is a local result within the paired sector, not stability against molecular clustering or non-axisymmetric and spin phases.

\section{Hydrogenic benchmarks and atomic amplitude calibration}
Write $a=a_X$ and use normalized spherical harmonics. The normalized radial functions are
\begin{align}
R_{10}(r)&=2a^{-3/2}e^{-r/a},\\
R_{20}(r)&=(2-r/a)e^{-r/(2a)}/(2\sqrt2a^{3/2}),\\
R_{21}(r)&=(r/a)e^{-r/(2a)}/(2\sqrt6a^{3/2}),
\end{align}
with $\int r^2|R|^2dr=1$. The momentum transform is $\phi(k)=\int d^3r\,e^{-ik\cdot r}\psi(r)$ with $\int_k|\phi|^2=1$. The reduced mass is $m_r=m/2$, $E_X=\hbar^2/(2m_ra^2)$, and $E_{\mathfrak n}=-E_X/\mathfrak n^2$; excitation energies are measured from $1s$.

The electric dipole operator is $e\mathbf r$ in the relative coordinate. For one polarization,
\begin{align}
\langle2p,0|z|1s\rangle&=256a/(243\sqrt2),\\
f_{1s,2p}&=\frac{2m_r(E_2-E_1)}{\hbar^2}|\langle z\rangle|^2=8192/19683,\\
\alpha_{2p}&=2e^2|\langle z\rangle|^2/(E_2-E_1)
=4\pi\epsilon_0\epsilon_ra^3(524288/177147).
\end{align}
The total static polarizability is $4\pi\epsilon_0\epsilon_ra^3(9/2)$, so the $2p$ fraction is $1048576/1594323$. No factor of three is applied to the $z$-polarized transition. The discrete two-body solver retains its finite-grid errors, which are tabulated in the reproducibility package rather than replaced by the exact binding energy.

For the anomalous quadratures of $D$ $A_D=(D_{12}+D_{21})/2$ and $P_D=(D_{12}-D_{21})/(2i)$, the induced fields are $\delta\Delta_A=\mathcal C A_D$ and $\delta\Delta_P=\mathcal C P_D$, so that $\delta h_{\rm anom}=-\delta\Delta_A\tau_x+\delta\Delta_P\tau_y$. The external probe signs are fixed independently as $U_A=f_\Delta\tau_x$ and $U_P=f_\Delta\tau_y$; an external source sign is not identified with a positive gap deformation. The amplitude and phase profiles are aligned with the real equilibrium gap and normalized in $(f,g)=a^3\int_k f^*g$, and orthogonalizing the normalized atomic $2s$ profile against this gap defines the internal probe. With $w_c=|F|^2/\int|F|^2$ and $h_A=\delta\Delta_A/\Delta$, the uniform-gap alignment is $|\int w_c h_A|^2/\int w_c|h_A|^2$. For $x=ka$ the Schr{\"o}dinger equation gives $\mathcal C\phi_n=E_X(x^2+n^{-2})\phi_n$, and, up to an irrelevant constant, the atomic relative gap deformation and weight are
\begin{equation}
h(x)=\frac{(4x^2-1)(1+x^2)}{(1+4x^2)^2},\quad w(x)=\frac{x^2}{(1+x^2)^4}.
\end{equation}
The integrals $N=\int_0^\infty w\,dx=\pi/32$, $A=\int_0^\infty wh\,dx=\pi/432$, and $B=\int_0^\infty wh^2\,dx=\pi/486$ give $A^2/(NB)=1/12$; all three are evaluated independently in the regression tests. The atomic weighted amplitude and phase fractions are each one-half. A nonzero global amplitude residue or a large unweighted alignment alone does not establish a collective uniform deformation.

\section{QRPA residues and complex response}\label{sm:sec:residues}
Let $Z_j=(X_j,Y_j)$ be a positive-frequency solution of main-text Eq.~(\ref{eq:qrpa}), normalized by $Z_j^T\sigma_zZ_j=X_j^TX_j-Y_j^TY_j=1$. Its partner $\bar Z_j=(Y_j,X_j)$ has frequency $-\Omega_j$ and norm $-1$, and for $S>0$ these vectors give the resolution $(z-\sigma_zS)^{-1}=\sum_j\bigl[Z_jZ_j^T\sigma_z/(z-\Omega_j)-\bar Z_j\bar Z_j^T\sigma_z/(z+\Omega_j)\bigr]$. The probe $U_B$ enters main-text Eqs.~(\ref{eq:tdhfb_x}) and (\ref{eq:tdhfb_y}) through the source vector $b_B=(\sqrt w\langle u_+|U_B|o_-\rangle,-\sqrt w\langle o_+|U_B|u_-\rangle)$, and main-text Eq.~(\ref{eq:chi}) contracts the solution with $a_A=(\sqrt w\langle o_-|U_A|u_+\rangle,\sqrt w\langle u_-|U_A|o_+\rangle)$. Hence
\begin{equation}
\chi_{AB}(z)=\sum_j\left[\frac{R^+_{AB,j}}{z-\Omega_j}-\frac{R^-_{AB,j}}{z+\Omega_j}\right],\quad
R^+_{AB,j}=2\,(a_A^TZ_j)(Z_j^T\sigma_zb_B),\quad
R^-_{AB,j}=2\,(a_A^T\bar Z_j)(\bar Z_j^T\sigma_zb_B).
\end{equation}
In the code the two components are stored in the order $(Y,X)$, so that $\sigma_z$ appears as $J=\mathrm{diag}(-1,+1)$ and the QRPA matrix as $JS$, with $S$ written in the same order. The reflection $p_z\to q-p_z$ (i.e., $k_z\to-k_z$, with $\bar{\mathbf k}$ the reflected momentum) maps the $X$ basis matrix at $\mathbf k$ onto the transposed $Y$ basis matrix at $\bar{\mathbf k}$ up to a fixed sign $\varphi_{\mathbf k}=\pm1$, and it commutes with $S$. The even and odd vectors are $(Y,X)=(a_{\mathbf k},\varphi_{\mathbf k}a_{\bar{\mathbf k}})/\sqrt2$ and $(-a_{\mathbf k},\varphi_{\mathbf k}a_{\bar{\mathbf k}})/\sqrt2$; $J$ exchanges the two sectors, so that in the basis $(a_e,a_o)$ the QRPA matrix becomes
\begin{equation}
JS\to\begin{pmatrix}0&H_O\\H_E&0\end{pmatrix},\qquad \Omega a_e=H_Oa_o,\qquad \Omega a_o=H_Ea_e,
\end{equation}
where $H_E$ and $H_O$ are the real symmetric restrictions of $S$ to the even and odd sectors. The norm becomes $X^TX-Y^TY=2a_e^Ta_o$, and the residues above follow by expanding $Z_j$ and the probe vectors in the two sectors. This real form is the one diagonalized numerically.
The negative-frequency partners and the inversion parity of the current must be retained; scalar diagonal magnitudes lose the relative amplitude--phase information. The spectral matrix is $-(\chi-\chi^\dagger)/(2\pi i)$. At finite $\eta$ the negative-frequency tails can make the full matrix indefinite even when the positive pole residues are positive semidefinite, so positivity of the full broadened matrix is not an appropriate test.

The verified principal pole is subtracted using its full residue rather than a fit; the complement contains other bound states and the continuum. A broadened maximum or a finite-rank level is not a second pole. A resonance claim requires control of the limiting continuum and a specified continuation through the branch cut \cite{Kurkjian2019,Phan2023}.

\section{Numerical algorithms and response convergence}\label{sm:sec:algorithms}
Equilibrium and number residuals, the variational gradient, and the weighted action are recorded for every state. Longitudinal convolutions use FFTs, and the Coulomb operator is applied with batched contiguous matrix products whose equivalence to the reference implementation is tested independently. Held-out frequencies are solved with full zero-start preconditioned GMRES and never enter the training basis of the reduced response models. Representation residuals, complex errors, spectral errors, and integrated windows are reported as separate diagnostics.

The rank-640 reduced response models on grids E and G were completed, but both fail the strict $10^{-7}$ full-vector training criterion; their maximum held-out complex amplitude errors are $2.4\times10^{-3}$ (E) and $3.8\times10^{-6}$ (G). All error figures quoted here are regenerated from the completed models and full reference columns.

\begin{table}[!htbp]\caption{Operator diagnostics at $na_X^3=0.3556$ on grids E and G. Goldstone residuals are in eV; other entries are relative. These verify the discrete identities and are not continuum error estimates.}\label{sm:tab:opchecks}\begin{tabular}{lrr}\hline Test&E&G\\\hline
Energy gradient&$1.03\times10^{-11}$&$4.10\times10^{-14}$\\
Goldstone&$4.67\times10^{-13}$&$2.45\times10^{-14}$\\
Number field Ward&$1.07\times10^{-12}$&$1.04\times10^{-12}$\\
Charge field Ward&$2.50\times10^{-10}$&$2.49\times10^{-10}$\\
Number continuity&$1.29\times10^{-12}$&$3.52\times10^{-13}$\\
Charge continuity&$1.64\times10^{-13}$&$3.04\times10^{-13}$\\
Continuum kinetic moment&$1.7\times10^{-8}$&$1.7\times10^{-8}$\\\hline\end{tabular}
\end{table}

The physical momentum is $qa_X=0.0176351$ ($q=0.1666276267$ nm$^{-1}$ for Ps), i.e., $q/k_F=0.00804574$ at $na_X^3=0.3556$, and each grid uses its own computed threshold. Grid H (Table~\ref{sm:tab:grids}) provides seven full amplitude-source columns, not a fine-frequency response matrix; its equilibrium field residual is about $9.1\times10^{-13}$ eV. At common frequencies the amplitude--amplitude discrepancy reaches about $14\%$ between E and G and $6\%$ between G and H, and some amplitude-source/phase-output discrepancies exceed $50\%$ for small signals. The seven-point G/H spectral $L^2$ discrepancy is $2.66\%$; sparse trapezoidal integrals do not prove convergence of the frequency quadrature.

For a cylindrical cutoff $K$ and $\Delta(k)\sim\Gamma/k^2$, the leading missing gap norm is
\begin{equation}
\delta\|\Delta\|^2\simeq\frac{a^3\Gamma^2}{4\pi^2K}(1+\pi/4),\qquad \Gamma=4\pi C\int_k F,
\end{equation}
obtained by integrating $k^{-4}$ over the exterior of the cylinder $\{\rho<K,|z|<K\}$. On grids E and G at high density this is about $3.8\%$ of the interior norm. It is a diagnostic, not an applied correction or a rigorous bound; convergence of absolute residues requires larger cutoffs or a controlled analytic-tail discretization of the same functional. The condensate-weighted diagnostics converge faster than the raw gap norm.

\begin{figure}[!htbp]\includegraphics[width=.95\textwidth]{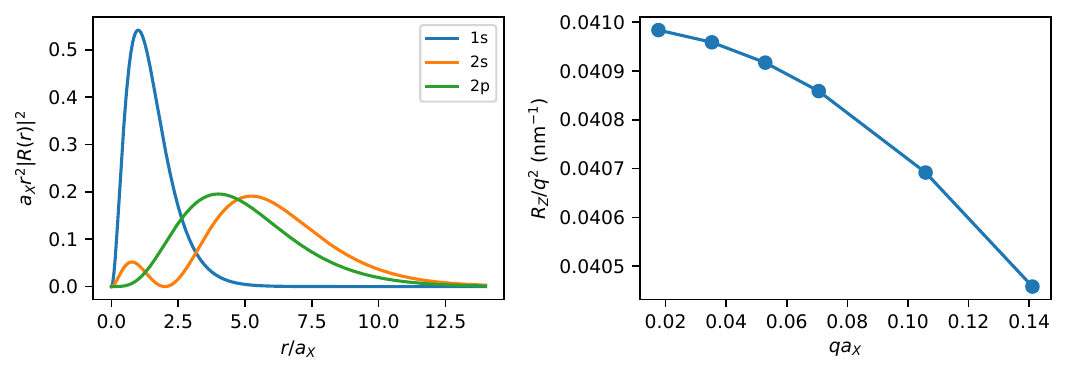}\caption{Normalized atomic radial probabilities from the analytic formulas above, and the computed scaling of the charge-pole residue.}\end{figure}
\begin{figure}[!htbp]\includegraphics[width=.95\textwidth]{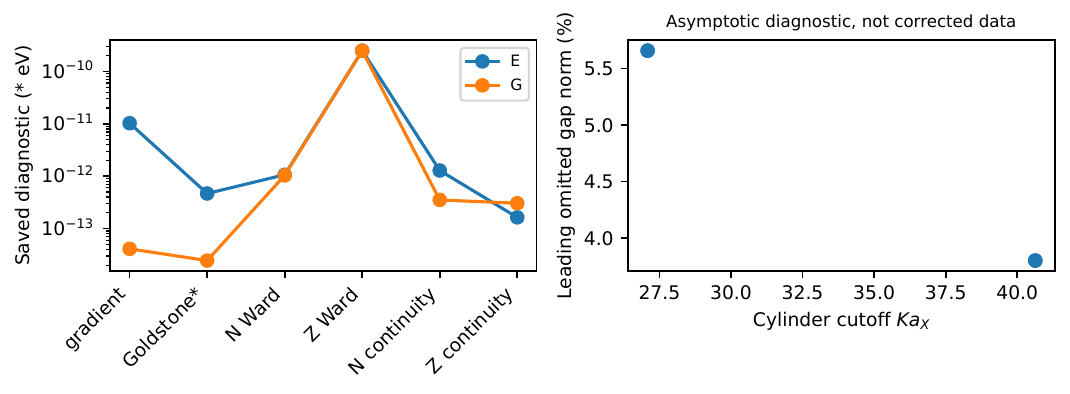}\caption{Conserving-operator diagnostics and the leading ultraviolet gap-norm estimate. Discrete Ward identities and continuum convergence are separate tests.}\end{figure}
\begin{figure}[!htbp]\includegraphics[width=.95\textwidth]{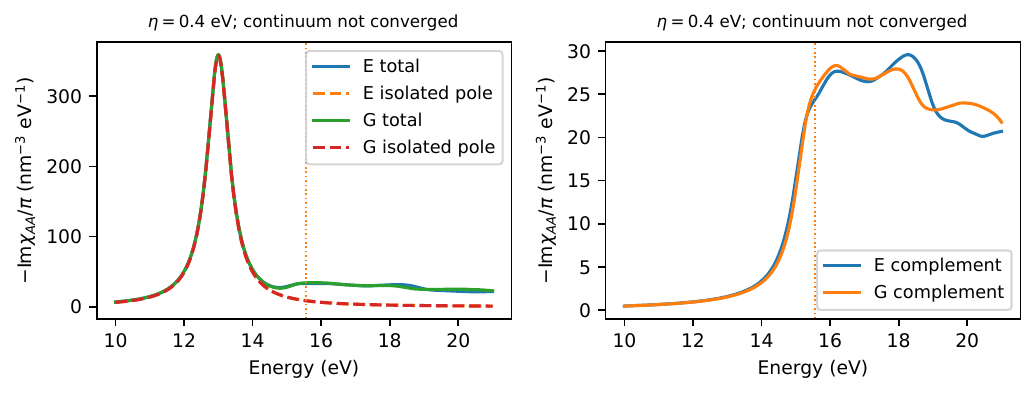}\caption{Amplitude response from the rank-640 models on grids E and G, with the verified isolated pole subtracted, at numerical broadening $\eta=0.4$ eV. The complementary continuum is qualitative and not uniformly grid converged; no additional resonance or width is inferred.}\end{figure}
\begin{figure}[!htbp]\includegraphics[width=.95\textwidth]{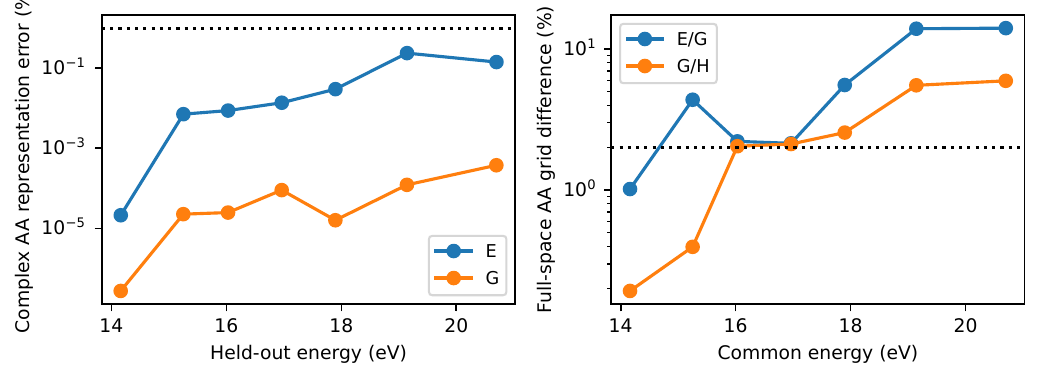}\caption{Held-out representation errors and full-space grid differences among E, G, and H. Passing a scalar amplitude check does not establish full-vector convergence.}\end{figure}

\section{Cutoff and longitudinal refinement of the principal pole}\label{sm:sec:cutoff}
Two grids refine the isolated pole beyond G (Table~\ref{sm:tab:grids}): Z, with $(N_r,N_z)=(320,9216)$ at the G cutoff and $m=2$, and U, with $(400,6912)$ at $Ka_X=60.94693516$ and $m=1$. Both retain $qa_X=0.0176351$ ($q=0.1666276267$ nm$^{-1}$ for Ps), and every equilibrium is reconverged to a field tolerance of $10^{-12}$ eV. The Coulomb functional, subtraction, number equation, induced fields, and normalized probes are unchanged. The grid-G eigenvector supplies only an initial direction; the continuation window is $10$--$14.5$ eV, and basis enrichment selects by physical overlap rather than by a prescribed eigenvalue. Full residuals are evaluated after solving the reduced problem.
\begin{table}[!htbp]\caption{Principal-pole refinement at $na_X^3=0.3556$ and fixed physical momentum. Absolute residues $R_A$ are finite-cutoff values, not continuum extrapolations.}\label{sm:tab:finalconv}\begin{tabular}{rrrrrrr}\hline Grid&$N_r$&$N_z$&$Ka_X$&$E_H$ (eV)&$\mathcal A_c$&$R_A$ (nm$^{-3}$)\\\hline
F&240&3072&27.088&12.999261&0.996149&458.7623\\
E&192&4608&40.631&12.998186&0.996140&448.8126\\
G&320&4608&40.631&13.002748&0.996151&449.5464\\
Z&320&9216&40.631&13.002782&0.996151&449.5519\\
U&400&6912&60.947&13.003896&0.996151&443.5604\\
\hline\end{tabular}
\end{table}
\begin{table}[!htbp]\caption{Operator checks on grids Z and U. The gradient test is a finite difference of the Fourier-pair quadratic interaction energy; stationarity is tested separately through the number and field residuals and the induced-field reconstruction.}\label{sm:tab:finalchecks}\begin{tabular}{lrr}\hline Diagnostic&Z&U\\\hline
Equilibrium field residual (eV)&$8.99\times10^{-13}$&$8.81\times10^{-13}$\\
Number residual (nm$^{-3}$)&$1.71\times10^{-13}$&$0$\\
Quadratic interaction gradient&$5.98\times10^{-12}$&$2.95\times10^{-12}$\\
Weighted self-adjointness&$2.63\times10^{-16}$&$1.28\times10^{-15}$\\
Goldstone residual (eV)&$7.15\times10^{-13}$&$1.25\times10^{-14}$\\
Number field Ward&$1.07\times10^{-12}$&$4.28\times10^{-12}$\\
Charge field Ward&$2.49\times10^{-10}$&$1.03\times10^{-9}$\\
Number continuity&$1.89\times10^{-12}$&$1.43\times10^{-13}$\\
Charge continuity&$3.41\times10^{-13}$&$2.51\times10^{-13}$\\
Number continuum kinetic moment&$1.73\times10^{-8}$&$2.15\times10^{-9}$\\
Charge continuum kinetic moment&$1.71\times10^{-8}$&$2.15\times10^{-9}$\\
\hline\end{tabular}
\end{table}
For the measured norm $N_\Delta=a^3\int_k|\Delta|^2$ define $M_A=N_\Delta R_A$, the residue numerator for an unnormalized gap-profile probe. The exact identity
\begin{equation}
\frac{R_A(K_2)}{R_A(K_1)}=\frac{M_A(K_2)}{M_A(K_1)}\frac{N_\Delta(K_1)}{N_\Delta(K_2)}
\end{equation}
separates the measured normalization change without an assumed tail correction. An unnormalized Gaussian pair source, $U_G=f_G\tau_x$ with $f_G=\exp[-a_X^2(\rho^2+k_z^2)/2]$ and $k_z$ the longitudinal relative momentum (centered at $p_z=q/2$), serves as an independent control. Because $f_G$ decays far inside every cutoff, its residue is insensitive to the ultraviolet tail of the gap; it is compared only with itself, not with the absolute gap-probe strength. $M_A$ has units eV$^2$ nm$^{-3}$ and $N_\Delta$ has units eV$^2$.

The Z and U residues are re-contracted in the weighted physical Nambu space, $R_A=2|\sum_kw_k f_k(D_{12}+D_{21})|^2$, without using the response basis. The two-component form of $D$ [main-text Eq.~(\ref{eq:tdhfb_xy})], the unit norm $X^TX-Y^TY=1$, and the weighted field ratios are rechecked from the saved arrays. Common-domain overlaps provide both the source interpolation norm and the retained target norm: U retains about $98.64\%$ of its unweighted induced-gap norm inside the G cylinder, so a near-unit common-domain overlap does not imply that all ultraviolet field weight has converged.
\begin{figure}[!htbp]\includegraphics[width=.95\textwidth]{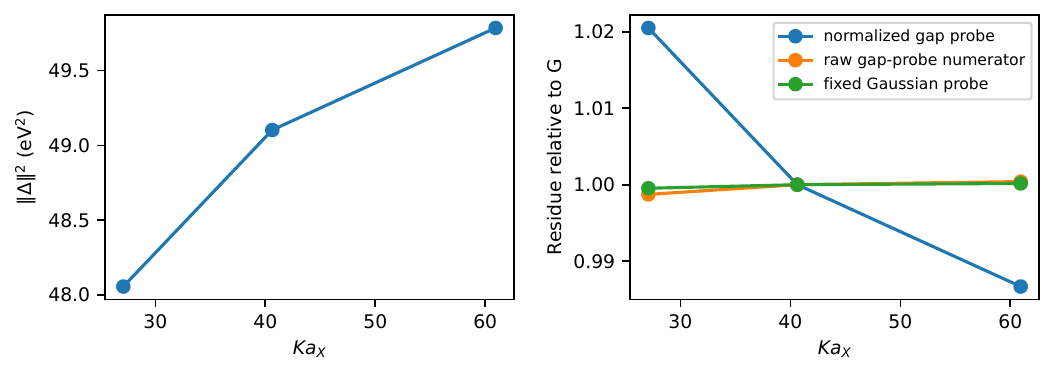}\caption{Measured gap norm and relative probe strengths across cutoffs. The small changes of the raw numerator and of the control, compared with the larger change of the normalized-gap residue, separate field character from probe normalization. No tail completion is applied.}\end{figure}
These refinements establish the isolated-pole energy and character at the stated precision; they do not converge the high-density continuum or provide a rigorous infinite-cutoff bound on the absolute residue.

\section{Radial equation of state}\label{sm:sec:eos}
The equation of state of the main text uses the radial double-cell quadrature with the same Coulomb functional, kernel, and cell-averaged kinetic projection as the radial reference of the main text. Each density has a central solve and four neighbors at relative density steps $\pm1\%$ and $\pm0.5\%$. Field residuals are below $10^{-11}$ eV and number residuals below $6\times10^{-12}$ nm$^{-3}$ for all $625$ solves on five grids: $N_k=720$, $1440$, $2880$ at $k_{\max}a_X=40$, and $N_k=720$ at $20$ and $2880$ at $80$ (fixed spacing).

Two numerical details are needed at low density. First, the solver starts from the dilute solution $F_k=\sqrt{n/2}\,\phi_{1s}(k)$ with gap $E_X(k^2a_X^2+1)F_k$ and warm-starts the neighbors. Second, for $\xi_k>0$ the occupation is evaluated as $\nu_k=\Delta_k^2/[2E_k(E_k+\xi_k)]$, which is algebraically identical to $\tfrac12(1-\xi_k/E_k)$. The subtractive form loses all significant digits when $\nu_k\ll1$, and at $na_X^3=1.185\times10^{-6}$ it placed the energy per pair below the two-body energy of the grid. Neither change alters the Hamiltonian or the fixed point; at $na_X^3=0.01185$ the solver reproduces the earlier radial solver to $10^{-9}$ eV.

The dilute coupling $g$ is obtained independently from $2\mu-\lambda_{\rm vac}=gn$ and from $e-\lambda_{\rm vac}=gn/2$; the two agree to $3.3\times10^{-5}$ relative for $na_X^3\le1.185\times10^{-5}$ and to $3.2\times10^{-4}$ at $na_X^3=1.185\times10^{-4}$, where the $O(n^2)$ terms, which differ between the two relations, become visible. Here $\lambda_{\rm vac}$ is the lowest eigenvalue of $2\epsilon_k-\mathcal C$ on the same grid. It ranges from $-6.7921$ to $-6.8018$ eV over the five grids, against the exact $-6.80285$ eV, which is why all low-density energies are measured from it. For a repulsive coupling $g$ between pairs of mass $M=2m$, $c_s^2=gn/M$, and the pair--pair length is $g/(4\pi b)=Mg/(4\pi\hbar^2)$; $g=13.61E_Xa_X^3$ gives $2.166a_X$. The relative deviation of $c_s$ from this law is $1.9\times10^{-3}$ at $na_X^3=1.185\times10^{-6}$, $1.1\times10^{-5}$ at $1.185\times10^{-5}$, and $-4.8\times10^{-4}$ at $1.185\times10^{-4}$. The value at $1.185\times10^{-4}$ is the expected density correction. The larger deviation at the lowest density is numerical: there a $1\%$ density step changes $\mu$ by only $5.5\times10^{-7}$ eV, so the finite-difference $d\mu/dn$ is least precise.

The Ps$_2$ reference is the nonrelativistic literature energy $-0.516003790$ hartree in units where all four masses equal $m$ \cite{Bubin2006}. With the hartree of mass $m$ equal to $4E_X$ this is $-1.032008E_X$ per pair, $0.032008E_X$ below $-E_X$, and applies to any equal-mass four-body system at the same $\epsilon_r$; for Ps ($E_h=27.2113862$ eV, the constants of the code) it gives $-7.020589$ eV per pair, $0.217743$ eV below $-E_X$. This energy is an external input, not computed here.

For the unpaired plane-wave Slater state the direct term vanishes by neutrality and
\begin{equation}
e_N=2\left[\tfrac35E_F-\tfrac3{4\pi}Ck_F\right],\quad
\mu_N=E_F-\frac{Ck_F}\pi,\quad
\frac{d\mu_N}{dn}=\frac{\tfrac23E_F-Ck_F/(3\pi)}{n}.
\end{equation}
These reproduce the stored normal-state energies of the three-dimensional calculation. With $C=2E_Xa_X$ and $b=E_Xa_X^2/2$, $d\mu_N/dn$ vanishes at $k_F=C/(2\pi b)$, i.e., $k_Fa_X=2/\pi$ and $na_X^3=8/(3\pi^5)=0.008714$ ($7.35\times10^{21}\,\mathrm{cm}^{-3}$ for Ps), and $e_N$ has its minimum $-(15/32)C^2/(\pi^2b)=-15E_X/(4\pi^2)=-0.3800E_X$ ($-2.585$ eV) at $k_F=5C/(8\pi b)$, i.e., $k_Fa_X=5/(2\pi)$.

Radial refinement converges at second order. At $na_X^3=0.01185$ the ratio of successive differences for $N_k=720\to1440\to2880$ is $3.98$ for $e$ and $\mu$. The $h^2$ Richardson values are $e=-6.28133$ eV, $\mu=-2.89125$ eV, and $\Delta(0)=5.37273$ eV, reproducing the radial reference values quoted in the main text. The energies plotted in the main-text equation-of-state figure are the unextrapolated $N_k=1440$ values ($e=-6.27878$ eV at $na_X^3=0.01185$). Their offset from the extrapolation is mostly the grid two-body error, which cancels in $P$, $c_s$, and $e-\lambda_{\rm vac}$.
\begin{table}[!htbp]\caption{Validation of the radial equation of state. ``Relative'' entries are maximum relative differences over all 25 densities unless a density is given. Grid differences are measured against $N_k=1440$, $k_{\max}a_X=40$.}\label{sm:tab:eos}
\begin{tabular}{lr}\hline
Test&Result\\\hline
$|d\mathcal E/dn-2\mu|$, all grids&$1.8\times10^{-9}$ eV\\
$n(2\mu-e)$ vs $n^2de/dn$ (relative)&$3.3\times10^{-5}$\\
$g$ from $\mu$ vs from $e$, $na_X^3\le1.185\times10^{-5}$&$3.3\times10^{-5}$\\
$c_s$ vs TDHFB Goldstone pole, $na_X^3=0.01185$&$1.0\times10^{-5}$\\
$d\mu/dn$ vs TDHFB static $q\to0$ response (B, E)&$2.6\times10^{-5}$\\
$c_s$: $N_k=720$ / $2880$&$2.4\times10^{-4}$ / $6.4\times10^{-5}$\\
$c_s$: $k_{\max}a_X=20$ / $80$&$7.8\times10^{-5}$ / $9.8\times10^{-6}$\\
$P$, all grids&$4.6\times10^{-4}$\\
3D grid B minus radial, $\mu$ / $e$ (uniform offsets)&$-0.0011$ / $-0.0023$ eV\\
\hline\end{tabular}
\end{table}
\begin{figure}[!htbp]\includegraphics[width=.95\textwidth]{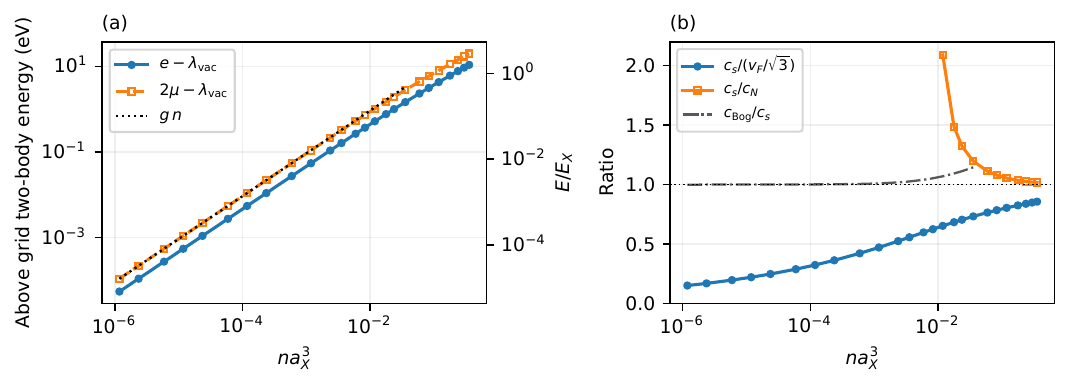}\caption{(a) Energy and twice the chemical potential above the two-body eigenvalue $\lambda_{\rm vac}$ of the same grid, with the linear dilute law $gn$ ($g=0.10977$ eV nm$^3$). (b) Sound velocity relative to $v_F/\sqrt3$ and to the normal-Fock value $c_N$ (defined above $na_X^3=8/(3\pi^5)=0.008714$), and the Bogoliubov velocity relative to $c_s$.}\label{sm:fig:eoslimits}\end{figure}
No real-frequency Goldstone pole was computed away from $na_X^3=0.01185$. At $na_X^3=0.03556$ and $0.3556$ the agreement with the static response tests $d\mu/dn$ through the compressibility sum rule, not the dynamical pole itself.

\section{External benchmark: Comte and Nozi\`eres}\label{sm:sec:cn}
Comte and Nozi\`eres \cite{Comte1982} studied the mean-field ground state of an isotropic, direct-gap electron--hole gas with an unscreened Coulomb interaction between free carriers. Their energy functional [their Eq.~(16)] keeps electron--electron and hole--hole exchange, has no Hartree term because of neutrality, and omits interband exchange. With $v_k^2=\nu_k$, $u_kv_k=F_k$, and pair kinetic energy $\hbar^2k^2/2m^*=2\epsilon_k$ for equal masses, it equals main-text Eq.~(\ref{eq:energy}) per paired spin block. Their Part I is spinless. In their Part II (J. Phys.\ 43, 1083) they state that in mean field the two spin species decouple and that the energy per pair equals the spinless result when $r_s$ is defined by the density of one spin direction. The map is therefore exact:
\begin{itemize}
\item \textit{Density and units:} $N_{\rm CN}=n/2$, $4\pi r_s^3/3=1/(N_{\rm CN}a_X^3)$, $\varepsilon_0=E_X$, $a_0=a_X$. CN's units are thus exactly the natural units of the main text, and $r_s=[3/(2\pi na_X^3)]^{1/3}$.
\item \textit{Pair quantities:} their pair quantities are twice ours, $\mu_{\rm CN}=2\mu$, $\Delta_{\rm CN}=2\Delta$, $E_{\rm CN}=2E$.
\end{itemize}

Their intermediate-density curves use a restricted two-parameter form for $u_kv_k/(u_k^2-v_k^2)$ [their Eq.~(34)]. Because the functional is the same, a complete minimization must give an energy no higher than theirs at every $r_s$. Their analytic results, by contrast, are exact properties of the shared functional and test our numerics directly. We solved the uniform equations at 54 densities ($r_s=0.8$--$62$) on four radial grids ($N_k=720$, $1440$, $2880$ at $k_{\max}a_X=40$, and $2880$ at $80$). All $1080$ solves converged, with field residuals below $10^{-11}$ eV. In CN's Appendix A, ``$4.217$'', ``$146.419$'' and ``$2.160$'' use the period as a thousands separator. Only this reading reproduces their printed $3(B+C)=-407\pi^2/9$ and their remark that $C'\approx0.58\,C$.
\begin{table}[!htbp]\caption{Exact mean-field results of Comte and Nozi\`eres (CN) for the shared functional, in units $\varepsilon_0=a_0=1$, compared with the present solutions. The $\mu$ coefficients are those of $(\mu_{\rm CN}+\varepsilon_0)/N$, obtained here from $(2\mu-\lambda_{\rm vac})/(E_XN)$ with $\lambda_{\rm vac}$ the grid two-body eigenvalue (cubic fits for $N\le5\times10^{-4}$). Ranges span the four grids.}\label{sm:tab:cn}
\begin{tabular}{lrr}\hline
Quantity (CN equation)&CN&This work\\\hline
$\mu$, first order, $26\pi/3$ (25)&$27.2271$&$27.211$--$27.227$\\
$\mu$, second order, $-407\pi^2/9$ (A.13)&$-446.33$&$-445.1$ to $-446.9$\\
$E_m$, first order, $118\pi/3$ (31)&$123.57$&$123.59$--$123.72$\\
$\Delta_0/[2\sqrt{64\pi N}]$, $N\to0$ (22)&$1$&$0.9992$ at $N=10^{-6}$\\
Hartree--Fock energy (36)&analytic&identical with $N_{\rm CN}=n/2$\\
\hline\end{tabular}
\end{table}

\begin{figure}[!htbp]\includegraphics[width=.95\textwidth]{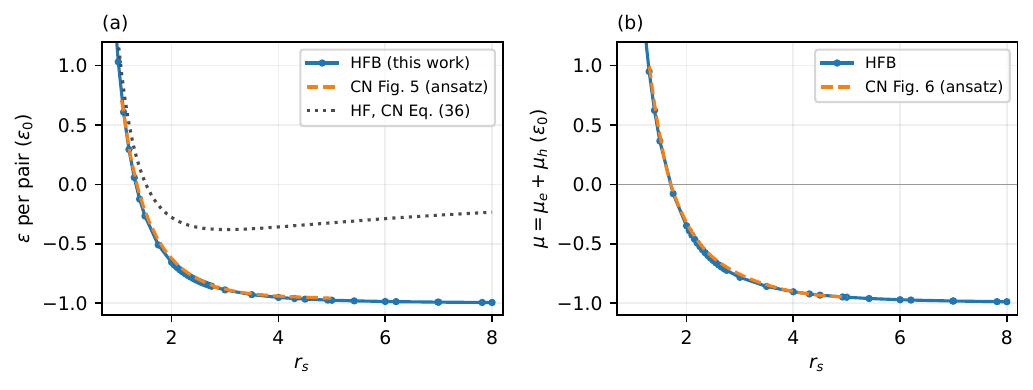}\caption{Comparison with Comte and Nozi\`eres (CN) in their units ($\varepsilon_0=E_X$, $a_0=a_X$, pair energies). Points are this work on the $N_k=1440$, $k_{\max}a_X=40$ grid; dashed curves are digitized from CN. (a) Energy per pair with CN's Hartree--Fock formula. (b) Pair chemical potential.}\label{sm:fig:cn}\end{figure}

For the variational curves we digitized the 600-dpi scans of CN Figs.~5 and 6. Tick marks calibrate a piecewise-linear map, and the read-off uncertainty is about $0.01\varepsilon_0$ (Fig.~\ref{sm:fig:cn}).
\begin{itemize}
\item \textit{Energy:} our energy per pair lies below CN's interpolation at every compared $r_s$ ($1.1$--$4.9$), by $0.003$--$0.046\,\varepsilon_0$, as the variational argument requires.
\item \textit{Chemical potential:} the pair chemical potentials agree to within $0.06\,\varepsilon_0$ (mean difference $-0.022\,\varepsilon_0$), and both change sign at $r_s=1.71$.
\end{itemize}
This benchmark tests the implementation of the mean-field functional. It does not test correlation, screening, or spin physics.

\section{Zero-momentum radial amplitude response}\label{sm:sec:qzero}
\textit{Reduction.} At $q=0$ write each radial Nambu block as $R=(1+\mathbf m\cdot\boldsymbol\tau)/2$ and $h=\mathbf b\cdot\boldsymbol\tau$ with $\mathbf b=(-\Delta,0,\xi)$. Then $i\hbar\dot R=[h,R]$ becomes $\hbar\dot{\mathbf m}=2\mathbf b\times\mathbf m$. The induced field of the radial functional applies the same kernel to every Nambu entry, $\delta\mathbf b=-\tfrac12A\,\delta\mathbf m$. The pairing and exchange fluctuations therefore enter with one pseudospin-isotropic kernel, and the Nambu identity (charge-difference) component decouples. Write $\delta\mathbf m=\alpha\,\mathbf e_A+\beta\,\hat y$, with $\mathbf e_A=(c,0,s)$, $c=\xi/E$, $s=\Delta/E$, and $\beta=-i\gamma$. The linearized equations then read
\begin{equation}
\Omega\alpha=-P\gamma,\quad \Omega\gamma=-Q\alpha-2u_{\rm ext},\quad P=2E-A,\quad Q=2E-(cAc+sAs).
\end{equation}
With $W=\mathrm{diag}(w)$, the matrix $WA$ is symmetric, because $A$ is the weighted gradient of a quadratic form (Sec.~\ref{sm:sec:quad}). Hence $\tilde A=W^{1/2}AW^{-1/2}$ is symmetric, and so are $\tilde P=2E-\tilde A$ and $\tilde Q=2E-(c\tilde Ac+s\tilde As)$. The mode energies satisfy $\Omega_n^2\in\mathrm{spec}(\tilde Q^{1/2}\tilde P\tilde Q^{1/2})$, with eigenvectors $y_n$. The amplitude vertex $f_\Delta\tau_x$ gives $\tilde u=W^{1/2}cf_\Delta$ and
\begin{equation}
\chi_{AA}(z)=4\tilde u^{T}(z^2-\tilde P\tilde Q)^{-1}\tilde P\tilde u=\sum_n R_n\left[\frac{1}{z-\Omega_n}-\frac{1}{z+\Omega_n}\right],\quad R_n=2\Omega_n(y_n^T\tilde Q^{-1/2}\tilde u)^2,
\end{equation}
with $z=\Omega+i\eta$, including both spin blocks; $z$, $\Omega_n$, and $\eta$ are energies. These eigenvalues and responses equal those of the full radial linearized TDHFB equations (dimension $4N_k$) to $10^{-11}$ and $10^{-10}$, respectively. For the character diagnostics, $\delta\Delta_A=\tfrac12A(c\alpha)$ and $\delta\Delta_P=\tfrac12A\gamma$.

\textit{Meshes.} The cells are those of the radial functional, with non-uniform edges:
\begin{itemize}
\item $n_1=600$, $1200$, or $2400$ uniform cells on $[0,k_1]$, with $k_1a_X=3$--$6$ chosen to contain the threshold region;
\item $n_1/4$ geometric cells to the cutoff $k_{\max}a_X=40$;
\item cutoffs $28$ and $56$ for the 1500-cell mesh.
\end{itemize}
At $na_X^3=0.01185$ the three graded meshes give $6.96553$, $6.96539$, and $6.96536$ eV for the $2s$ mode, consistent with $O(\Delta k^2)$ convergence.

\textit{Contour continuation.} The radial integration is moved to $p=t+ih(t)$, with $h(0)=h(k_{\max})=0$. For $k_m>0$,
\begin{equation}
h(t)=-\tan\phi\,(t-k_m)\,e^{-(t-k_m)^2/\sigma^2}\tanh[t/(0.3k_m)];
\end{equation}
for $k_m=0$ the tanh factor is omitted. With this choice both real-axis roots of $2E(p)=\Omega$ move off the contour on the side that continues $\Omega+i0$, and the image of the cut leaves $E_{th}$ into the lower half plane.
\begin{itemize}
\item \textit{Kernel.} For $k,p$ on the contour, the kernel $\ln|(k+p)/(k-p)|$ continues to $\ln(k+p)-\ln[\mathrm{sgn}(t_p-t_k)(p-k)]$, so the double-cell quadrature is evaluated unchanged on complex edges.
\item \textit{Equilibrium.} The gap and Fock equations are solved again on the complex cells. The chemical potential is either held at its real-axis value or adjusted so that the contour density equals $n$; the second prescription is needed in the dilute limit. The two agree to $1.6\times10^{-5}$ in $\chi_{AA}$ at $na_X^3=0.01185$.
\item \textit{Contours.} Four contours are used: $(\phi,\sigma a_X)=(0.30,0.6)$, $(0.45,0.8)$, $(0.60,1.0)$, and $(0.45,1.3)$.
\end{itemize}

\textit{Validation} (densities $na_X^3=1.185\times10^{-6}$--$0.3556$):
\begin{itemize}
\item \textit{Residuals:} field residuals $\le10^{-11}$ eV and Goldstone residual $\|\tilde P\tilde s\|/\|\tilde s\|\le6\times10^{-11}$ eV at $na_X^3=0.01185$--$0.3556$ ($\le3\times10^{-10}$ at $na_X^3=1.185\times10^{-3}$, $\le3\times10^{-9}$ at $1.185\times10^{-6}$), on the real axis and on every contour.
\item \textit{Contour density:} the defect is $\le4\times10^{-5}$.
\item \textit{Physical sheet:} the contour response at $z=\Omega+0.4i$ eV matches the real-axis spectral sum to $6\times10^{-4}$.
\item \textit{$\eta=0$ response:} $\chi_{AA}(\Omega+i0)$ differs by $\le2.1\times10^{-5}$ between contours and $\le1.5\times10^{-5}$ between the 1500- and 3000-cell meshes, for all sampled $\Omega$ whose roots lie more than three cells from the contour.
\item \textit{Bound states:} the $2s$ eigenvalue has $|\mathrm{Im}\,\Omega|\le2.4\times10^{-4}$ eV on all contours.
\item \textit{Dilute limit:} at $na_X^3=1.185\times10^{-6}$ the levels $5.10212$, $6.04704$, $6.37780$, and $6.53093$ eV reproduce $E_X(1-1/\mathfrak n^2)$ for $\mathfrak n=2$--$5$ to $0.2$ meV, with $\mathcal A_c=0.08341$ and $f_A=0.49995$.
\end{itemize}
\begin{table}[!htbp]\caption{Radial $q=0$ results. $E_{2s}$: Richardson extrapolation of the 750-, 1500-, and 3000-cell meshes at $k_{\max}a_X=40$; cutoffs $28$ and $56$ shift it by $-1$ to $+4$ meV. $k_m$: momentum of the minimum of $E_k$. $R_{\rm pred}=C^2/(4\beta)$; $R_{\rm eff}$: same-parity spacing of the last converged bound levels. $\mathcal A_c$, $f_A$: $2s$ character. $w_{2s}$, $w_{\rm ser}$: fractions of the dynamic inverse moment $\sum_{n\ge1}R_n/\Omega_n$ carried by the $2s$ mode and by the other bound levels. Energies in eV for Ps; divide by $E_X=6.80285$ eV for natural units, e.g., $R_{\rm pred}/E_X=1.0003$ at $na_X^3=1.185\times10^{-6}$.}\label{sm:tab:qzero}
\begin{tabular}{lrrrrrrrrr}\hline
$na_X^3$&$E_{2s}$ (eV)&$E_{th}$ (eV)&$k_ma_X$&$R_{\rm pred}$ (eV)&$R_{\rm eff}$ (eV)&$\mathcal A_c$&$f_A$&$w_{2s}$&$w_{\rm ser}$\\\hline
$1.185\times10^{-6}$&5.10210&6.80299&0.000&6.805&6.702&0.08341&0.49995&0.23&0.10\\
$1.185\times10^{-3}$&5.36483&7.28553&0.000&10.060&9.569&0.17779&0.46460&0.28&0.11\\
0.01185&6.96535&10.22078&0.544&6.339&6.908&0.83302&0.53909&0.50&0.11\\
0.03556&8.73557&12.26670&0.963&2.493&2.570&0.96693&0.73264&0.63&0.06\\
0.1185&11.10724&14.31781&1.509&1.231&1.247&0.99021&0.87389&0.66&0.03\\
0.3556&13.00218&15.56018&2.194&0.664&0.664&0.99616&0.93698&0.59&0.02\\
\hline\end{tabular}
\end{table}

\textit{Threshold.} The bound levels near threshold are not continuum artifacts:
\begin{itemize}
\item they converge under refinement (64 resolved levels at $na_X^3=0.01185$, the first 16 converged to $2\%$ of $E_{th}-\Omega_n$);
\item they stay real under contour deformation;
\item their parity-paired oscillator density extrapolates to within $5$--$11\%$ of $-\mathrm{Im}\,\chi_{AA}(E_{th}+i0)/\pi$ for $na_X^3\le0.03556$ (too few converged pairs above that).
\end{itemize}
For $k_m>0$ the levels alternate in parity about $k_m$, and every second level carries almost no amplitude weight. Because the amplitude probe couples to the radial pseudospin component $\alpha_k$ through $c_k\alpha_k$, with $c_k=\xi_k/E_k$ changing sign at $k_m$, the parity of the eigenvector components does not by itself fix the probe weight. At $na_X^3=0.3556$ the reflection overlaps of the $\alpha$ and $\gamma$ components about $k_m$ are $+0.999$ and $+0.996$ for the dark levels 2 and 4 and $-0.998$ for the bright level 3.

\begin{figure}[!htbp]\includegraphics[width=\textwidth]{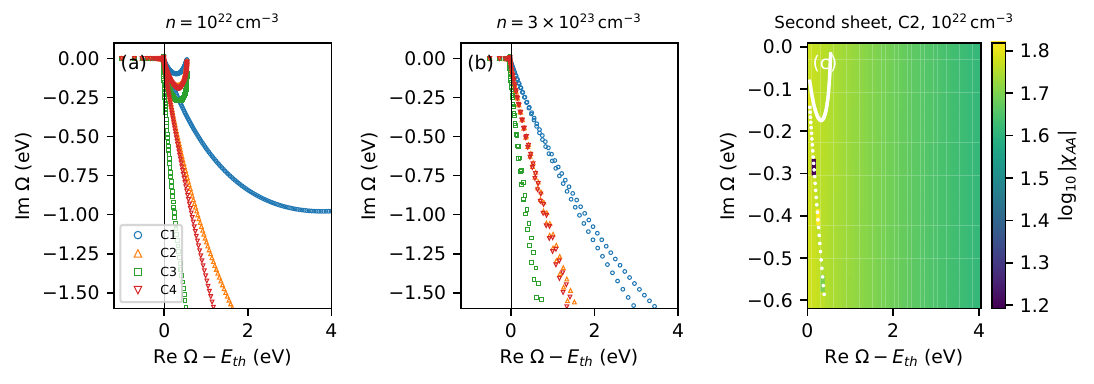}\caption{(a,b) Complex eigenvalues of the contour-continued $q=0$ problem for four contours (1500 cells). Bound levels stay on the real axis; the two continuum branches (roots inside and outside $k_m$) rotate with the contour; no eigenvalue is common to all contours off the axis. (c) $\log_{10}|\chi_{AA}|$ on the second sheet at $na_X^3=0.01185$, contour $(0.45,0.8)$; white points are that contour's eigenvalues.}\label{sm:fig:qzero_complex}\end{figure}

\textit{Second sheet.} No complex eigenvalue in $0<\mathrm{Re}\,\Omega-E_{th}<6$ eV is common to all four contours at any density (Fig.~\ref{sm:fig:qzero_complex}). On the 3000-cell mesh only two contours were run. Their four coincidences at $na_X^3=0.01185$ lie $0.014$--$0.021$ eV from both cut images, within the $0.012$--$0.038$ eV band of ordinary continuum eigenvalues: they mark where the two cut images cross. The searched region is bounded by the rotated cuts, whose images are saved.

These results are limited to $q=0$ and $l=0$. At finite $q$ the series disperses and mixes with other angular momenta, so the finite-$q$ continuum statements of the main text are unchanged.

\textit{Null test of the alignment diagnostic.} Table~\ref{sm:tab:null} lists $\mathcal A_c$, $f_A$, and the amplitude residue relative to the $2s$ mode for the next three bound s-wave levels, from the saved radial eigenvectors; no new eigensolve was made. Between the 1500- and 3000-cell meshes the tabulated quantities change by at most $0.9\%$. At $na_X^3=0.3556$ the bright third level has eigenvector components predominantly odd about $k_m$ (see above), and its large $\mathcal A_c$ shows that the condensate weight alone cannot distinguish the $2s$ mode at high density, which is instead distinguished by its residue and binding.
\begin{table}[!htbp]\caption{Null test: alignment $\mathcal A_c$, amplitude fraction $f_A$, and amplitude residue $R_A$ relative to the $2s$ mode for the next three bound s-wave levels at $q=0$ (3000 cells, $k_{\max}a_X=40$). Level 1 is the $2s$-derived mode.}\label{sm:tab:null}
\begin{tabular}{rrrrr}\hline $na_X^3$&level&$\mathcal A_c$&$f_A$&$R_A/R_{2s}$\\\hline
$0.01185$&2&0.36484&0.32790&$1.18\times10^{-1}$\\
&3&0.43585&0.34262&$6.21\times10^{-2}$\\
&4&0.38352&0.32533&$3.14\times10^{-2}$\\
$0.3556$&2&0.00311&0.07825&$1.34\times10^{-4}$\\
&3&0.97474&0.87851&$2.65\times10^{-2}$\\
&4&0.00370&0.07863&$2.19\times10^{-5}$\\\hline
\end{tabular}\end{table}

\textit{Density tangent.} The overlap $\mathcal T_n$ of main-text Eq.~(\ref{eq:tangent}) uses $g_n=\partial_{\ln n}\Delta/\Delta$ from three- and five-point stencils in $\ln n$ on the saved grid-B equilibria (Table~\ref{sm:tab:tangent}); the range in the table is the stencil spread. With ordinary, unweighted momentum integrals the fixed-shape and density-tangent overlaps are $0.984$ and $0.990$ at $na_X^3=0.03556$, and $0.998$ and $0.768$ at $0.3556$.
\begin{table}[!htbp]\caption{Condensate-weighted fixed-shape alignment $\mathcal A_c$ and density-tangent overlap $\mathcal T_n$ of the principal even mode on grid B at $qa_X=0.0176351$.}\label{sm:tab:tangent}
\begin{tabular}{rrr}\hline $na_X^3$&$\mathcal A_c$&$\mathcal T_n$\\\hline
$0.01185$&0.833&0.924--0.927\\
$0.03556$&0.96692&0.96361--0.96367\\
$0.1185$&0.990&0.81997--0.82014\\
$0.3556$&0.996&0.600--0.601\\\hline
\end{tabular}\end{table}
\begin{figure}[!htbp]\includegraphics[width=.9\textwidth]{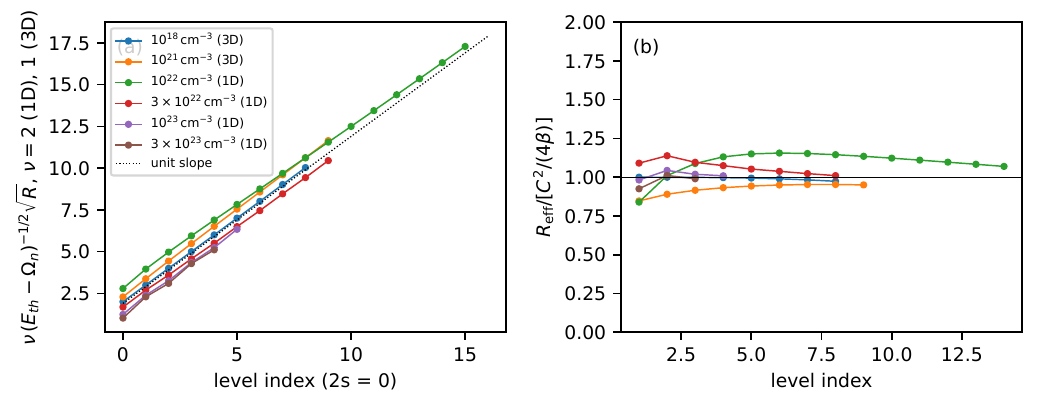}\caption{Coulomb series below threshold. (a) $\nu(E_{th}-\Omega_n)^{-1/2}\sqrt{R_{\rm pred}}$ versus level index, with $\nu=2$ for the one-dimensional series ($k_m>0$) and $\nu=1$ for the three-dimensional one ($k_m=0$); the dotted line has unit slope. (b) Same-parity effective Rydberg constant divided by $C^2/(4\beta)$. Converged levels only.}\label{sm:fig:qzero_rydberg}\end{figure}

\section{Rotational symmetry of the cylindrical discretization}\label{sm:sec:rotation}

In the rotationally invariant continuum at $q=0$ an isotropic equilibrium
makes the TDHFB operator block diagonal in $l$. The finite cylindrical
cutoff and quadrature preserve axial symmetry and admit coupling between
different even $l$ in the axisymmetric sector. We tested the unmodified
cylindrical operator at $n=1.8\times10^{23}\,\mathrm{cm}^{-3}$ per species ($na_X^3=0.2134$), the density of the angular cluster of the main text.
The B and F equilibria were reused. One E equilibrium was converged on the
standard grid at the same density. These are operator tests, without new
collective-mode eigensolves.

We used $u_l=f(k)Y_{l0}$ with normalized spherical harmonics for
$l=0,2,4$. The smooth bump envelopes were centered at $17.45$ and
$23\,\mathrm{nm}^{-1}$ with support half-widths of $9$ and
$19\,\mathrm{nm}^{-1}$, respectively. The first centers on the sampled
quasiparticle minimum. With $c_k=\xi_k/E_k$ and $s_k=\Delta_k/E_k$, the
tangent directions are $A=c_k\tau_x+s_k\tau_z$ and $i\tau_y$. The latter is
a real phase coordinate, with the factor of $i$ accounted for in the
operator action. In these coordinates $\mathcal L_0(u A)$ has an $i\tau_y$
coefficient $Q u$, and $\mathcal L_0(u i\tau_y)$ has an $A$ coefficient
$P u$. This follows from $H=E(c_k\tau_z-s_k\tau_x)$ and
$R=(I-H/E)/2$. We verified tangency, output closure and agreement with
separately evaluated $P$ and $Q$ convolutions. The operator conventions
are the same as in the QRPA equations. The probe norms are positive
quadrature norms of the tangent coefficients, with a common spin and
Nambu trace factor canceling. No positive-frequency symplectic eigenvector
normalization is assigned to these probes.

For each block we formed $M_{l'l}=\langle u_{l'},\mathcal L_0 u_l\rangle_w$
between opposite tangent quadratures, with scalar coefficients and the
cylindrical momentum measure. We report $G^{-1/2}M G^{-1/2}$, where
$G_{l'l}=\langle u_{l'},u_l\rangle_w$. The probe support makes these
matrix elements interior measurements. A separate spherical sampling
over $0.5\leq k\leq80\,\mathrm{nm}^{-1}$ used
$d^3k/(2\pi)^3=2\pi k^2\,dk\,d(\cos\theta)/(2\pi)^3$.
The directional leakage is the projected component norm divided by the
full action norm on that same domain. The input-probe leakage measures
the interpolation baseline. The results of two sampling prescriptions
are retained separately. The analytic angular Gram errors were
$2.1\times10^{-15}$ and $1.4\times10^{-14}$ for 64 and 96 angular
nodes. The independent spherical scalar reference uses the existing
radial double-cell quadrature for a matched angle-averaged background.
An auxiliary isotropic tangent-frame control uses angle-averaged gap and
exchange fields in the measured interior with the original cylindrical
Coulomb quadrature. This control is not a second self-consistent
equilibrium and does not symmetrize the production operator.

\begin{table}[!htbp]
\centering
\caption{Signed $q=0$ probe matrix elements in meV on the original
equilibria. Each entry gives the amplitude-input ($Q$) and phase-input ($P$)
values. The transpose has the same value within numerical weighted
self-adjointness. The final column gives the maximum $0\leftrightarrow4$
spherical leakage over the two input quadratures for the near-minimum
envelope.}
\begin{tabular}{lrrrrr}
\hline\hline
 & \multicolumn{2}{c}{Near minimum} & \multicolumn{2}{c}{Broad} & \\
Grid & $M_{04}^{Q}, M_{04}^{P}$ & $M_{02}^{Q}, M_{02}^{P}$
 & $M_{04}^{Q}, M_{04}^{P}$ & $M_{02}^{Q}, M_{02}^{P}$ & Leakage \\
\hline
B & $1.120,1.898$ & $-1.119,-2.172$ & $-0.164,-0.142$ & $0.362,0.328$ & $0.00296$ \\
F & $-0.268,-0.363$ & $0.372,0.440$ & $-0.068,-0.064$ & $0.117,0.108$ & $0.00172$ \\
E & $-1.507,-1.970$ & $1.784,2.151$ & $-0.237,-0.223$ & $0.345,0.314$ & $0.00414$ \\
\hline\hline
\end{tabular}
\label{sm:tab:cylrotation}
\end{table}

At fixed $K$ and $N_z$, increasing $N_r$ from B to F reduces both $0$--$4$
matrix-element magnitudes for both envelopes. The near-minimum values also
change sign. E uses a larger $K$ and different $N_r,N_z$, at the same
longitudinal spacing. Its magnitudes increase relative to F, so this
comparison cannot isolate the cutoff effect or establish monotonic
convergence. The auxiliary isotropic frame retains near-minimum
$0$--$4$ magnitudes of $0.976$--$1.786$, $0.310$--$0.395$, and
$1.633$--$2.068$ meV on B, F, and E. Thus anisotropy of the equilibrium
fields alone cannot account for the measured probe matrix elements.

The cylindrical input Gram defects are at most $1.8\times10^{-5}$,
$3.9\times10^{-6}$ and $3.9\times10^{-5}$ on B, F and E. The maximum
forbidden input leakage over the tested directions is $2.06\times10^{-3}$,
$7.75\times10^{-4}$ and $2.01\times10^{-3}$ in the primary spherical
sampling. This floor limits the leakage interpretation, especially for
the broad envelope. For the near-minimum $0\to4$ test, the two spherical
samplings give the same matrix-element signs as cylindrical quadrature
but differ by up to $0.76$ meV on B, $0.054$ meV on F and $0.43$ meV
on E. These are sampling sensitivities. The scalar diagonal matrix
elements on the isotropic-frame control agree with the independent
1200-cell radial quadrature within $2.19$, $0.85$ and $3.14$ meV on B,
F and E, respectively. Its change between 600 and 1200 cells was at most
$0.49$ meV. Tangency and independent action checks pass at roundoff.
The field residuals were below $10^{-12}$ eV, and the largest
Goldstone action residual was $2.13\times10^{-12}$ eV.

\textit{Conclusion.}
The saved finite-$q$ doublet splittings are $0.590$ meV on B and
$1.506$ meV on F. The near-minimum probes detect a numerical angular
coupling on a comparable energy scale, especially on B, which warrants
caution about assigning the individual mixed characters a physical origin.
The results vary with grid, envelope and projection procedure. A
probe matrix element does not supply the coupling between the two
symplectically normalized cluster modes, and the saved finite-$q$
splittings do not give the unperturbed $q=0$ scalar--$l=4$ separation.
Because these couplings appear at $q=0$, where rotational invariance forbids them, they are numerical. Combined with the power-counting estimate of the main text, which places direct physical $l=0\leftrightarrow l=4$ mixing at $qa_X=0.0176$ near $10\,\mu$eV, the tests indicate that the redistribution of angular character in the cluster is predominantly a discretization artifact; the estimate is not a rigorous bound on the mode-specific coupling. An independent, converged $l=4$ spectrum and a mode-specific
coupling comparison remain open.

\section{Reproduction and remaining numerical work}
The repository deposited in Zenodo (DOI: \href{https://doi.org/10.5281/zenodo.24837276}{10.5281/zenodo.24837276}) provides source code, compact plotting data, table fragments, saved validation records, and SHA-256 checksums. Figure and table reproduction uses these saved inputs. The complete rank-640 response models and full production arrays are outside the repository. The separate grid-G release archive contains the baseline arrays read by the targeted isolated-pole refinements on Z and U. The \texttt{--full Z} and \texttt{--full U} commands run those refinements. The original density scans, response training, and radial contour campaign are represented by saved publication data where used. The software environment was Python 3.8.10, NumPy 1.24.4, SciPy 1.10.1, and Matplotlib 3.7.5; the rank-640 response calculation on grid G had a recorded peak resident memory of 41.8 GiB, and the targeted grid-U pole calculation peaked at 20.7 GiB.

At $q=0$ the s-wave continuum is obtained from the radial reduction (Sec.~\ref{sm:sec:qzero}). A quantitatively converged finite-$q$ complementary continuum would still require matched-cutoff longitudinal and radial refinement of the continuum resolvents, control of the ultraviolet probe normalization, and enrichment of the failing response channels. An independent grid-G equation of state and curvature scan would strengthen the high-density thermodynamic and stability tests. Neither $\eta=0.4$ eV nor isolated finite-grid eigenvalues determine a lifetime. Spin structure, competing phases, short-distance correlations, and annihilation are left to future work.
\end{document}